\documentclass[11pt]{article}
\usepackage[margin=1in]{geometry}
\usepackage{amsmath,amssymb,amsthm}
\usepackage{booktabs}
\usepackage{enumitem}
\usepackage{subcaption}
\usepackage{tikz}
\usepackage[hidelinks]{hyperref}

\newtheorem{theorem}{Theorem}[section]
\newtheorem{lemma}[theorem]{Lemma}
\newtheorem{proposition}[theorem]{Proposition}
\theoremstyle{definition}
\newtheorem{definition}[theorem]{Definition}
\newtheorem{remark}[theorem]{Remark}
\newtheorem{claim}{Claim}

\newcommand{\OPT}{\operatorname{OPT}}
\newcommand{\exc}{\operatorname{exc}}
\newcommand{\ch}{\operatorname{ch}}
\newcommand{\emp}{\varnothing}
\newcommand{\eps}{\epsilon}
\newcommand{\Nsq}{N_{\mathrm{sq}}}
\newcommand{\Ndg}{N_{\mathrm{dg}}}
\newcommand{\cC}{\mathcal{C}}

\tikzset{
  zz/.style={scale=0.44},
  vx/.style={circle,fill=black,inner sep=1pt},
  iso/.style={circle,draw=black,thick,inner sep=2.2pt},
  on/.style={line width=1.7pt},
  off/.style={gray!40,line width=0.5pt},
  pon/.style={line width=1.7pt},
  poff/.style={gray!55,line width=0.5pt,dash pattern=on 1.8pt off 1.8pt}}
\newcommand{\LadBase}[3]{%
  \foreach \j in {0,...,#3} {\draw[off] (#1+\j,#2)--(#1+\j,#2+1);}
  \pgfmathtruncatemacro{\lastcut}{#3-1}%
  \foreach \j in {0,...,\lastcut} {\draw[off] (#1+\j,#2)--(#1+\j+1,#2);
                                   \draw[off] (#1+\j,#2+1)--(#1+\j+1,#2+1);}}
\newcommand{\LadDots}[3]{\foreach \j in {0,...,#3} {\node[vx] at (#1+\j,#2) {};
                                                    \node[vx] at (#1+\j,#2+1) {};}}
\newcommand{\LR}[3]{\draw[on] (#1+#3,#2)--(#1+#3,#2+1);}
\newcommand{\LT}[3]{\draw[on] (#1+#3,#2+1)--(#1+#3+1,#2+1);}
\newcommand{\LB}[3]{\draw[on] (#1+#3,#2)--(#1+#3+1,#2);}
\newcommand{\LadPorts}[7]{%
  \draw[#4] (#1,#2+1)--(#1-0.62,#2+1); \draw[#5] (#1,#2)--(#1-0.62,#2);
  \draw[#6] (#1+#3,#2+1)--(#1+#3+0.62,#2+1); \draw[#7] (#1+#3,#2)--(#1+#3+0.62,#2);}

\title{A $17/13$-Approximation for the Subcubic Graphic TSP}
\author{Michael Wigal\\
  {\small Independent Researcher}\\
  {\small\texttt{michael.wigal.math@gmail.com}}
  \and
  Youngho Yoo\\
  {\small Department of Mathematics}\\
  {\small Florida State University}\\
  {\small\texttt{yyoo2@fsu.edu}}}
\date{}

\begin{document}

\maketitle

\begin{abstract}
In the \emph{graphic traveling salesman problem} we are given a connected graph and the goal is to find a minimum-length closed walk visiting every vertex.
We give a polynomial-time algorithm that finds such a closed walk of length at most $\frac{17}{13}\approx 1.308$ times the optimum in a connected graph with maximum degree three, attaining an approximation ratio below the integrality gap $\frac43$ of the subtour elimination relaxation of the subcubic graphic TSP.

\end{abstract}

\section{Introduction}

In the \emph{metric traveling salesman problem}, we are given a connected graph $G=(V,E)$ with nonnegative edge lengths $d: E\to \mathbb{R}_{\ge0}$, and the goal is to find a \emph{tour} (a closed walk visiting all vertices) minimizing the total length.
The metric TSP is NP-hard to approximate within a factor of less than $\frac{123}{122}$~\cite{KLS}.
On the other hand, Christofides~\cite{Chr} and Serdyukov~\cite{Ser} independently gave a $\frac32$-approximation algorithm for the metric TSP in the 1970s.
This approximation ratio had stood for over four decades until an improved ratio of $(\frac32-\eps)$, for some small $\eps$, was obtained by Karlin, Klein, and Oveis Gharan~\cite{KKOdet,KKO}, see also \cite{GKL}. The same bound was established for the integrality gap of the subtour elimination linear programming relaxation of the metric TSP~\cite{KKOgap}.
It has been conjectured that this integrality gap is at most $\frac43$ and that the metric TSP admits a $\frac43$-approximation algorithm, see~\cite{Goe,OSS}. The latter would follow from a polynomial-time algorithmic proof of the $\frac43$ integrality gap conjecture.

A particularly well-studied class of the metric TSP in relation to the integrality gap conjecture is the \emph{graphic TSP}, which is an instance of the metric TSP with $d(e)=1$ for all $e\in E$.
In other words, it is the problem of finding a minimum-length tour in an \emph{unweighted} connected graph.
The graphic TSP is NP-hard to approximate within a factor of less than $\frac{535}{534}$~\cite{KS12,KS}, and even when restricted to \emph{subcubic} graphs (graphs with maximum degree three), it is NP-hard to approximate within a factor of less than $\frac{685}{684}$~\cite{KS}.
Moreover, the graphic TSP on subcubic graphs already contains instances whose subtour elimination relaxations have integrality gaps approaching $\frac43$~\cite{Wil}.
Thus, despite its relative simplicity, the subcubic graphic TSP retains both the hardness of approximation and the conjectured worst-case behavior in the integrality gap of the metric TSP.

This has led to substantial interest in understanding and improving the approximation ratio for the graphic TSP~\cite{MS,Mucha,OSS,SV} and its restriction to subcubic graphs~\cite{BSvSS,GLS,MS}.
Currently, the best known approximation ratio is $\frac75$ for the general graphic TSP due to Seb\H{o} and Vygen~\cite{SV} and $\frac43$ for the subcubic graphic TSP due to M\"omke and Svensson~\cite{MS}.
The latter work actually proves a uniform upper bound: every simple $2$-connected subcubic graph on $n$ vertices has a tour of length at most $\frac43n-\frac23$, and such a tour can be found in polynomial time.
Since $n$ is a trivial lower bound on both the length of a tour and the optimal value of the subtour elimination relaxation, this upper bound gives the $\frac43$ approximation ratio and implies that the integrality gap of the subcubic graphic TSP is exactly $\frac43$.
Moreover, this upper bound is best possible; there are infinitely many subcubic graphs $G$ on $n$ vertices with $\OPT(G)=\frac43n-\frac23$~\cite{Wil}, where $\OPT(G)$ is the minimum length of a tour of $G$.

Our main result is a $\frac{17}{13}$-approximation algorithm for the subcubic graphic TSP, achieving an approximation ratio \emph{below} the integrality gap $\frac43$ for this class of problems.
\begin{theorem}\label{thm:main}
There is a deterministic polynomial-time algorithm that, given a connected graph $G$ of maximum degree at most three, returns a tour of length at most $\frac{17}{13}\OPT(G)$.
\end{theorem}
Note that for a related problem, the \emph{$s$-$t$ path graphic TSP}, a similar separation was obtained by Traub and Vygen~\cite{TV}, who gave a $1.497$-approximation algorithm, beating the established integrality gap of $\frac32$ for that problem.

For the graphic TSP on \emph{cubic} graphs (graphs where every vertex has degree three), better bounds on the approximation ratio are known.
After a long sequence of improvements~\cite{AGG,BSvSS,CLS,CL,DKM,GLS,WYY,vanZuylen} from the $\frac32$ ratio of Christofides and Serdyukov, the best known approximation ratio for the graphic TSP on simple cubic graphs is $\frac54$, due to Wigal, Yoo, and Yu~\cite{WYY}.
\begin{theorem}[{\cite[Theorem~1.1]{WYY}}]\label{thm:WYY-overview}
Let $G$ be a simple $2$-connected subcubic graph on $n=k+s$ vertices with $k$ vertices of degree three and $s$ vertices of degree two. Then there is a tour $U$ of length $\ell(U)\le n+\frac k4+\frac s2-1=\frac32n-\frac14k-1$,
and such a tour can be found in polynomial time.
\end{theorem}
Note that this implies an upper bound of $\frac54$ on the integrality gap of the cubic graphic TSP, whereas the best known lower bound on the integrality gap is $\frac76$~\cite{BSvSS}.

If $G$ has relatively few vertices of degree two, that is, $k$ is large and $s$ is small relative to $n$, then Theorem~\ref{thm:WYY-overview} gives a tour whose length is close to $\frac54n$.
However, if $k$ is small and $s$ is close to $n$, then it gives a tour whose length is close to $\frac32n$, which is above the $\frac43n$ guarantee of M\"omke and Svensson~\cite{MS}.
The main idea of this paper is to construct a different tour that is close to optimal when $k$ is small and take the shorter of the two tours.

\subsection{Overview of the Algorithm}\label{sec:overview}

Let $G$ be a connected subcubic graph.
We may assume without loss of generality that $G$ is $2$-connected and simple because every bridge is crossed exactly twice by every optimal tour and deleting loops and parallel edges does not change the length of an optimal tour.
We also assume that $G$ is not a cycle.
Let $n=k+s$ be the number of vertices of $G$, where $k$ is the number of vertices of degree three and $s$ is the number of vertices of degree two.

Let us call a cycle in a subcubic graph \emph{short} if it contains at most four vertices of degree three.
Our algorithm is particularly straightforward when the input graph $G$ has no short cycles, and we give a complete description for this case here.

\paragraph{Kernels and Even Subgraphs.}
We first suppress the degree-two vertices of $G$ to obtain a cubic multi-graph $K$.
To each edge $e$ of $K$ we assign a \emph{mass} $\mu_e$ equal to the number of suppressed vertices on it.
Note that $K$ has $k$ vertices and has total mass $s$.
We call such a graph $K$ a \emph{kernel}; formally, a kernel is a loopless bridgeless connected cubic multi-graph with nonnegative integer edge masses such that no two edges of mass $0$ are parallel.
In a kernel, a short cycle has length 2, 3, or 4, which we call a \emph{digon}, \emph{triangle}, or \emph{square}, respectively.
A subgraph of $K$ is \emph{massless} if all of its edges have mass $0$.

A graph is \emph{even} if every vertex has even degree.
Since $K$ is cubic, an even subgraph $F$ of $K$ forms vertex-disjoint cycles and possibly some isolated vertices.
The \emph{excess} of an even subgraph $F$ of $K$ is
\[\exc(F):=i(F)+2c(F)+\mu(K\setminus F),\]
which counts the number $i(F)$ of vertices of $K$ incident to no edge of $F$, twice the number $c(F)$ of its cycles, and the total mass $\mu(K\setminus F)$ of the edges of $K$ omitted by $F$.
Note that the last term counts the isolated vertices on the edges omitted by $F$ when the even subgraph is lifted to $G$.
We write $\exc^*(K)=\min_F\exc(F)$, where the minimum is over all even subgraphs $F$ of $K$.
The notion of excess was introduced by Dvo\v{r}\'ak, Kr\'al', and Mohar~\cite{DKM}, who observed that minimizing the length of a tour is equivalent to minimizing the excess of an even subgraph.
\begin{lemma}[{\cite[Observation~6]{DKM}}]\label{lem:excess-overview}
In linear time, we can construct from any even subgraph $F$ of $K$ a tour of $G$ of length $n-2+\exc(F)$, and from any tour $U$ of $G$ an even subgraph $F$ of $K$ with $n-2+\exc(F)\le\ell(U)$.
In particular,
$\OPT(G)=n-2+\exc^*(K)$.
\end{lemma}
Thus, Theorem~\ref{thm:WYY-overview} is equivalent to the statement that an even subgraph $F$ of $K$ with $\exc(F)\le\frac{k}4+\frac{s}2+1$ can be found in polynomial time.

\paragraph{The Matching Tour without Short Cycles.}\label{sec:algonoshortcycles}
Suppose $G$ has no short cycles.
Then every cycle of $K$ has at least five vertices, so every even subgraph $F$ of $K$ satisfies $c(F)\le\frac15(k-i(F))$, and
\begin{align}
\exc(F)&\le i(F)+\tfrac25(k-i(F))+\mu(K\setminus F)
\label{eq:excess-girth-five}\\
&\le \exc(F)+\tfrac25k.
\label{eq:excess-girth-five-upper}
\end{align}
Since $K$ is cubic, if $F$ is an even subgraph of $K$, then its complement $J=E(K)\setminus F$ is a $V(K)$-join of $K$ (for a graph $H$ and $T\subseteq V(H)$, a \emph{$T$-join} is an edge set $J\subseteq E(H)$ whose odd-degree vertices are exactly $T$).
Every vertex of $K$ has odd degree (one or three) in $J$, and has degree three if and only if it is incident to no edge of $F$.
Hence, $2|J|=\sum_{v\in V(K)}\deg_{J}(v)=k+2i(F)$, and the right-hand side of \eqref{eq:excess-girth-five} is equal to
\[
\tfrac35i(F)+\tfrac25k+\mu(J)
=\tfrac35\big(|J|-\tfrac{k}{2}\big)+\tfrac25k+\mu(J)
=\tfrac{k}{10}+\sum_{e\in J}\big(\mu_e+\tfrac35\big).
\]
Thus, the right-hand side of \eqref{eq:excess-girth-five} can be minimized exactly by computing a minimum-cost $V(K)$-join with edge costs $(\mu_e+\frac35)$, which can be done in polynomial time via standard reductions to minimum-cost perfect matching~\cite{EJ,GLSbook}.
Our full algorithm generalizes the reduction that replaces each vertex of $K$ by a triangle gadget~\cite[Section~8.5]{GLSbook}.
Computing this minimum-cost $V(K)$-join $J$ and taking $F=E(K)\setminus J$ gives an even subgraph of $K$ whose excess is at most $\frac25k$ above the optimal excess, by~\eqref{eq:excess-girth-five-upper}.
By Lemma~\ref{lem:excess-overview}, we obtain a tour $U_1$ of length at most $\OPT+\frac25k$.

\paragraph{The Other Tour without Short Cycles.}
In the case that $G$ has no short cycles, we apply Theorem~\ref{thm:WYY-overview} directly to obtain a tour $U_2$ with length at most $\frac32n-\frac14k-1$.

\paragraph{Linking the Two Bounds.}

Since $n\le\OPT$, we have
\begin{equation}\label{eq:girth-five-linking}
\begin{aligned}
  13\min\{\ell(U_1),\ell(U_2)\}
  &\le 5\ell(U_1)+8\ell(U_2)\\
  &\le 5\big(\OPT+\tfrac25k\big)+8\big(\tfrac32\OPT-\tfrac14k-1\big)\\
  &\le 17\OPT-8.
\end{aligned}
\end{equation}
Hence, computing both tours and taking the shorter one gives a tour of length $\min\{\ell(U_1),\ell(U_2)\}\le\frac{17}{13}\OPT$.

In the remainder of the paper we describe the general form of the algorithm that can handle arbitrary connected subcubic graphs.
For the matching tour (Section~\ref{sec:outlineshortcycles}), we replace clusters of short cycles by a matching gadget, which is possible if and only if a certain exchange condition of valuated $\Delta$-matroids is satisfied (Section~\ref{sec:matchgadget}).
Thus, for certain configurations of short cycles there is an additional cost to use a matching gadget, and this may cause the matching tour length to exceed $\OPT+\frac25k$.
To make the calculation in \eqref{eq:girth-five-linking} go through, we refine the algorithm of Wigal, Yoo, and Yu with reduction rules for exactly those short-cycle configurations to compensate for the additional cost (Section~\ref{sec:othertour}).
We then put these modified tour bounds together in Section~\ref{sec:linkingtwo}.

\section{The Matching Tour}\label{sec:outlineshortcycles}
Since $K$ is cubic, any two cycles that share a vertex also share an edge, and the connected subgraphs of $K$ formed by clustering short cycles have a particularly simple structure.
More precisely, a \emph{region} of $K$ is a subgraph of $K$ that is induced by the vertex set of a connected component of the graph obtained from $K$ by deleting all edges that do not lie on a short cycle.
Each region is either a single vertex (a \emph{singleton}) or induced by a maximal connected union of short cycles, and the regions partition the vertices of $K$.
The edges leaving a region $R$ (i.e., edges of the edge cut $\delta(R)$) are its \emph{ports}, and we write $E_\partial$ for the set of all ports of regions of $K$.

A \emph{ladder} $L_r$ is the graph obtained from two vertex-disjoint paths on $r$ vertices by adding, for each $j=1,\ldots,r$, an edge (called the \emph{$j$-th rung}) joining the $j$-th vertices of the two paths.
Its \emph{corners} are the four endpoints of the two paths.
\begin{lemma}\label{lem:regions-overview}
Let $K$ be a kernel.
Then every region has at most four ports, and a region with four ports is a ladder $L_r$ ($r\ge2$) with one port incident to each of the four corners.
Moreover, each region has pathwidth at most 5.
\end{lemma}
Hence, for each region $R$, there is a bounded number of ways in which an even subgraph of $K$ can use the ports of $R$.
More precisely, a \emph{state} of a region $R$ is a set $S$ of its ports with $|S|$ even.
A state represents a choice of ports of $R$ used by an even subgraph of $K$.
For a state $S$, let $T_S$ be the vertices of $R$ incident to an odd number of ports in $S$.
If $F$ is an even subgraph of $K$, then its restriction to $R$ is a $T_S$-join $J$ of $R$, where $S$ is the set of ports of $R$ used by $F$.
The excess that $J$ contributes to $\exc(F)$ within $R$ is the \emph{local excess} of $J$, defined as
\[
\exc_{R,S}(J)=i_S(J)+2c(J)+\mu(R\setminus J),
\]
where $i_S(J)$ is the number of vertices of $R$ incident to no edge of $J\cup S$, and $c(J)$ counts the cycles of $J$.
Note that a vertex incident to two ports of $S$ and no edge in $J$ is not counted toward $i_S(J)$, and the masses of ports are not included in the local excess.
We write $\exc(R,S)=\min_J\exc_{R,S}(J)$, where the minimum is over all $T_S$-joins of $R$.

The goal is to choose states $S_R$ for all regions $R$ simultaneously so that states of adjacent regions agree on the ports joining them (in this case we say that the states $(S_R)$ are \emph{compatible}), and so that the even subgraph $F$ of $K$, formed by combining the minimum-excess local $T_{S_R}$-joins of the regions $R$, has small excess.
Toward this goal, we use a minimum-cost perfect matching on an auxiliary graph obtained from $K$ by replacing each region by a small gadget that, ideally, exactly represents the optimal local excesses for all the possible states of that region.
If such gadgets exist, then we can optimize the excess of $F$ over the isolated vertices, cycles, and omitted masses inside regions (through the minimum-excess local joins) as well as the omitted masses of the edges joining two regions (through the perfect matching).
This does not account for the excess contributed by cycles that go through multiple regions, but such cycles have at least five vertices of $K$ (since short cycles lie inside regions), so they collectively contribute at most $\frac25k$ to $\exc(F)$, as in \eqref{eq:excess-girth-five} and \eqref{eq:excess-girth-five-upper}, and the same calculations in Section~\ref{sec:algonoshortcycles} with Theorem~\ref{thm:WYY-overview} give the desired approximation guarantee.

However, not all regions can be represented by a gadget; we discuss exactly when this is possible in Section~\ref{sec:matchgadget}.
For such regions, we artificially increase some of their local costs so that they can be represented by gadgets, and compute the perfect matching using these modified costs.

To account for this required increase, as well as the excess contributed by cycles that go through multiple regions, we assign to each region $R$ a number $\alpha_R$, which we call the \emph{allowance} of $R$, that gives an upper bound on these costs (Section~\ref{sec:charges-overview}).
This will yield a tour $U_1$ of length at most $\OPT+\alpha(K)$, where $\alpha(K)=\sum_R\alpha_R$.

\subsection{Matching Gadgets}\label{sec:matchgadget}

A \emph{profile} $p$ of a region $R$ is a function that assigns a number $p(S)$ to every state $S$ of $R$.
For example, $\exc(R,\cdot)$ is a profile that gives the minimum local excess for each state.
A \emph{gadget} for a region $R$ is a graph $D$ with edge costs and a designated vertex, a \emph{terminal}, for each port of $R$.
For each state $S$ of $R$, let $\bar S$ be the set of ports of $R$ not in $S$, and let $D(S)$ denote the graph obtained from $D$ by deleting the terminals corresponding to the ports of $\bar S$.
We say that a gadget $D$ \emph{realizes} a profile $p$ of $R$ if there is a constant $c_D$ such that for every state $S$ of $R$, a minimum-cost perfect matching of $D(S)$ has cost $p(S)-c_D$.
A profile $p$ is \emph{realizable} if there is a gadget $D$ that realizes $p$.

For a profile $p$ of a region $R$ with four ports, the states of $R$ form four unordered \emph{complementary pairs} $(S,\bar S)$.
We call $p(S)+p(\bar S)$ the \emph{pair sum} of $p$ on $(S,\bar S)$.
When the ports are numbered $1,2,3,4$, we write a state as the list of its ports, for example $13$ for $\{1,3\}$ and $\emp$ for the empty state.

A realizable profile $p$ of a region with four ports must have its minimum pair sum attained at least twice.
Indeed, suppose a gadget $D$ realizes $p$, let $(S,\bar S)$ be any complementary pair, and let $M,M'$ be minimum-cost perfect matchings of $D(S)$ and $D(\bar S)$.
Then each terminal of $D$ is matched by exactly one of $M,M'$ and every other vertex of $D$ is matched by both $M,M'$, so $M\triangle M'$ contains two paths joining the four terminals in pairs.
Exchanging $M$ and $M'$ along one of them, with endpoints $a,b$, gives perfect matchings of $D(S')$ and $D(\bar S')$, where $S'=S\triangle\{a,b\}$, of the same total cost, so $p(S')+p(\bar S')\le p(S)+p(\bar S)$ for a different complementary pair $(S',\bar S')$.
Hence, if $(S,\bar S)$ minimizes the pair sum of $p$, then so does $(S',\bar S')$.

This property is, up to sign, the four-element case of the exchange axiom of valuated $\Delta$-matroids~\cite{DW}, \cite[Definition~3.6(iii)]{W}, and the argument above is the four-terminal case of Murota's observation that minimum-cost matchings define valuated $\Delta$-matroids~\cite[p.~567]{Mur97}.
In fact, this property characterizes the realizability of profiles.

\begin{lemma}\label{lem:gadget}
Every profile of a region with at most three ports is realizable.
A profile of a region with four ports is realizable if and only if the minimum of its four pair sums is attained at least twice.
Every realizable profile has a gadget with at most six vertices, which can be constructed in polynomial time.
\end{lemma}

Let $K$ be a kernel and suppose that every region $R$ is given a realizable profile $p_R$ (the profiles we use are obtained in Lemma~\ref{lem:profile-overview} below).
For each region $R$, let $D_R$ be a gadget realizing $p_R$ with gadget constant $c_{D_R}$.
The \emph{matching graph} $\widehat K$ is the graph obtained from the disjoint union of these gadgets by adding, for each port edge $e\in E_\partial$ of $K$, an edge joining the two corresponding terminals with cost $\mu_e$.
Then a perfect matching $M$ of $\widehat K$ corresponds to a choice of compatible states $(S_R)$ for all regions $R$, where $S_R$ contains the port edges corresponding to the edges of $\widehat K$ that are \emph{not} in $M$, and a minimum-cost perfect matching of $\widehat K$ has cost
\begin{equation}\label{eq:matching-cost}
 \min_{(S_R)}\Bigl(\sum_R\bigl(p_R(S_R)-c_{D_R}\bigr)+\mu\Bigl(E_\partial\setminus\bigcup_R S_R\Bigr)\Bigr),
\end{equation}
where the minimum is over all collections $(S_R)$ of compatible states.

\subsection{Charges and Adequate Allowances}\label{sec:charges-overview}
We first account for the costs of cycles through multiple regions by putting a charge on each state of each region.
Since such cycles have at least five vertices and have excess 2, they cost on average at most $\frac25$ per vertex of $K$.

For a state $S$ of a region $R$, a $T_S$-join consists of cycles, isolated vertices, and $\frac12|S|$ \emph{open paths}, each joining a pair of endpoints in $R$ of two ports of $S$.
Note that an open path can be a single vertex incident to two ports of $S$.
In an even subgraph $F$ of $K$, the cycles that go through multiple regions consist of (at least two) open paths of local joins of the regions they enter and ports joining those regions.

Define the \emph{charge} of a state $S$ of a region $R$ to be
\[
 \ch_R(S)=\begin{cases}
  0 & \text{if }S=\emp,\\[2pt]
  \frac25\min\{d+1,4\} & \text{if }|S|=2,\\[2pt]
  \min\{\frac25|V(R)|,\frac{16}5\} & \text{if }|S|=4,
 \end{cases}
\]
where $d$ is the distance in $R$ between the endpoints in $R$ of the two ports of $S$.
In other words, if $|S|=2$, then we charge the open path $\frac25$ per vertex (up to four vertices) of a shortest path in the region with the same endpoints, and if $|S|=4$, then $\ch_R(S)$ is an upper bound on the sum of these charges for the two open paths.

The \emph{charged local excess} of $(R,S)$ is
$
 \exc^+(R,S)=\exc(R,S)+\ch_R(S).
$

The following lemma shows that the charged local excess accounts for the local excess within regions as well as the excess contributed by cycles through multiple regions.
\begin{lemma}\label{lem:charged-overview}
Let $K$ be a kernel and let $F$ be an even subgraph of $K$.
For each region $R$ of $K$, let $S_R$ be the set of ports of $R$ in $F$, and let $J_R=F\cap E(R)$.
Suppose that each $J_R$ is a minimum-excess $T_{S_R}$-join of $R$.
Then,
\[
 \exc(F)\le\sum_R\exc^+(R,S_R)+\mu(E_\partial\setminus F).
\]
\end{lemma}

Note that if $R$ has at most three ports, then $\exc^+(R,\cdot)$ is a realizable profile by Lemma~\ref{lem:gadget}.
A region $R$ with four ports is \emph{separating} if $K-V(R)$ is disconnected, and \emph{nonseparating} otherwise.
A state $S$ of $R$ is \emph{valid} if some even subgraph of $K$ uses exactly the ports in $S$ at $R$.
Note that the only case where a state is not valid is when $R$ is separating, $K-V(R)$ has two components, each containing endpoints of two ports of $R$, and $S$ contains one port to each component.
In this case, we can make $\exc^+(R,\cdot)$ realizable by modifying its values on invalid states to satisfy the condition of Lemma~\ref{lem:gadget} (e.g., setting its value to be $0$ on all invalid states $S$).
Thus, the only regions that may require an increase in costs are the nonseparating regions with four ports.

The allowance $\alpha_R$ of a region $R$, which does not depend on the states of $R$, serves two purposes.
First, $\alpha_R$ must cover all possible charges of states of $R$; that is, $\exc^+(R,S)\le\exc(R,S)+\alpha_R$ for all valid states $S$.
Second, if $R$ has four ports and is nonseparating, then $\alpha_R$ must cover the increase in costs that may be required to make the profile $\exc^+(R,\cdot)$ realizable; that is, there must exist a realizable profile $p_R$ such that $\exc^+(R,S)\le p_R(S)\le\exc(R,S)+\alpha_R$ for all states $S$.

Suppose such a profile $p_R$ exists.
For $j=1,2,3,4$, let $\sigma_j(R)$ be the $j$-th smallest of the four pair sums of $\exc(R,\cdot)$, counted with multiplicity, and let $\sigma^+_j(R)$ be the $j$-th smallest of the four pair sums of $\exc^+(R,\cdot)$ (we call these the \emph{charged pair sums}).
Choose a complementary pair $(S,\bar S)$ attaining $\sigma_1(R)$.
Then $p_R(S)\le\exc(R,S)+\alpha_R$ and $p_R(\bar S)\le\exc(R,\bar S)+\alpha_R$, which give $p_R(S)+p_R(\bar S)\le\sigma_1(R)+2\alpha_R$.
Let $\pi$ be the smallest pair sum of $p_R$, so that $\pi\le\sigma_1(R)+2\alpha_R$.
By Lemma~\ref{lem:gadget}, $\pi$ is attained on two complementary pairs, and since $\exc^+(R,\cdot)\le p_R$, those two complementary pairs have charged pair sums at most $\pi$, so $\sigma^+_2(R)\le\pi$.
Hence $\sigma^+_2(R)\le\sigma_1(R)+2\alpha_R$.
This gives the following necessary conditions on $\alpha_R$, and we show that they are also sufficient.
\begin{definition}\label{def:tau-overview}
A number $\alpha_R$ is an \emph{adequate allowance} for a region $R$ if
\begin{enumerate}[label=\textup{(A\arabic*)}]
\item\label{ad:pointwise-overview} $\exc^+(R,S)\le\exc(R,S)+\alpha_R$ for every valid state $S$ of $R$; and
\item\label{ad:pairsum-overview} $\sigma^+_2(R)\le \sigma_1(R)+2\alpha_R$, if $R$ has four ports and is nonseparating.
\end{enumerate}
\end{definition}

\begin{lemma}\label{lem:profile-overview}
If $\alpha_R$ is an adequate allowance for a region $R$, then there is a realizable profile $p_R$ such that
$\exc^+(R,S)\le p_R(S)\le \exc(R,S)+\alpha_R$
for every valid state $S$ of $R$.
Such a profile $p_R$ can be found in polynomial time.
\end{lemma}

\subsection{The Matching Tour Bound}
The following bound holds for any choice of adequate allowances.
We defer our explicit choice of allowances to Section~\ref{sec:linkingtwo}.
\begin{proposition}\label{prop:matching-overview}
There is a polynomial-time algorithm that, given $K$ and an adequate allowance $\alpha_R$ for each region $R$ of $K$, computes an even subgraph $F_1$ of $K$ with
$
 \exc(F_1)\le\exc^*(K)+\alpha(K),
$
where $\alpha(K)=\sum_R\alpha_R$ is the total allowance.
\end{proposition}

\begin{proof}
Let $\widehat K$ be the matching graph for the profiles $p_R$ of Lemma~\ref{lem:profile-overview}, and let $Z$ be the minimum cost of a perfect matching of $\widehat K$ plus all the gadget constants $c_{D_R}$.
Let $(S_R)$ be a collection of states attaining the minimum in~\eqref{eq:matching-cost}.
Let $F_1$ be the even subgraph of $K$ that is the union of all minimum-excess local $T_{S_R}$-joins and the states $S_R$.
By Lemmas~\ref{lem:charged-overview} and~\ref{lem:profile-overview} and by~\eqref{eq:matching-cost},
\[
 \exc(F_1)
 \le \sum_R\exc^+(R,S_R)+\mu(E_\partial\setminus F_1)
 \le \sum_R p_R(S_R)+\mu(E_\partial\setminus\bigcup_R S_R)=Z.
\]

Now let $F^*$ be a minimum-excess even subgraph of $K$, and let $S_R^*$ be its state in each region $R$.
These states are compatible and valid, so by our choice of $Z$ and Lemma~\ref{lem:profile-overview},
\[
\begin{aligned}
 Z
 &\le \sum_Rp_R(S_R^*)+\mu(E_\partial\setminus F^*)\\
 &\le \sum_R\exc(R,S_R^*)+\mu(E_\partial\setminus F^*)
       +\alpha(K)\\
 &\le \exc(F^*)+\alpha(K),
\end{aligned}
\]
where the last inequality holds because each $\exc(R,S_R^*)$ is at most the local excess of the restriction of $F^*$ to $R$, and the sum omits the excess contributed by cycles that go through multiple regions.
Hence $\exc(F_1)\le\exc^*(K)+\alpha(K)$.

The profiles and gadgets can be found in polynomial time by Lemmas~\ref{lem:profile-overview} and~\ref{lem:gadget}.
The minimum-excess local joins can be computed in polynomial time because each region has pathwidth at most 5 by Lemma~\ref{lem:regions-overview}, and a minimum-cost perfect matching of $\widehat K$ can be found in polynomial time~\cite{E}.
\end{proof}

\subsection{Unbalanced Squares and Ladders}

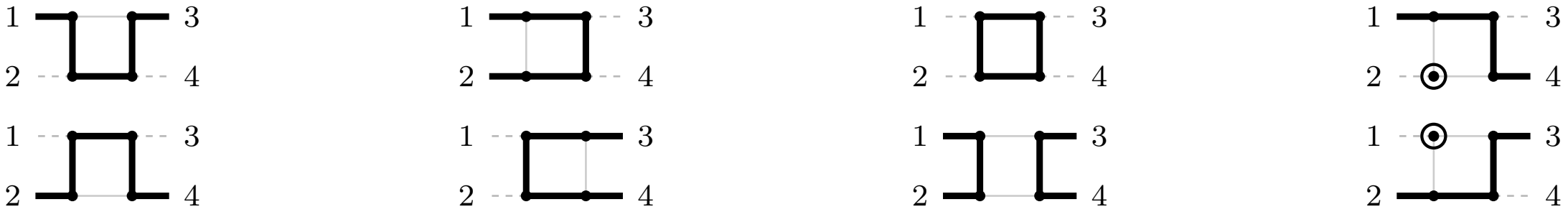
\begin{figure}[t]
\centering
\tikzset{sq/.style={scale=0.55}}
\newcommand{\SqLabels}[1]{\begin{scope}[font=\scriptsize]
 \node[left] at (-0.62,#1+1) {$1$}; \node[left] at (-0.62,#1) {$2$};
 \node[right] at (1.62,#1+1) {$3$}; \node[right] at (1.62,#1) {$4$};\end{scope}}
\begin{subfigure}{0.24\textwidth}
\centering
\begin{tikzpicture}[sq]
\LadBase{0}{2}{1}\LadPorts{0}{2}{1}{pon}{poff}{pon}{poff}
\LR{0}{2}{0}\LB{0}{2}{0}\LR{0}{2}{1}\LadDots{0}{2}{1}
\LadBase{0}{0}{1}\LadPorts{0}{0}{1}{poff}{pon}{poff}{pon}
\LR{0}{0}{0}\LT{0}{0}{0}\LR{0}{0}{1}\LadDots{0}{0}{1}
\SqLabels{2}\SqLabels{0}
\end{tikzpicture}
\caption{$(13,24)$: $\lambda$}
\end{subfigure}\hfill
\begin{subfigure}{0.24\textwidth}
\centering
\begin{tikzpicture}[sq]
\LadBase{0}{2}{1}\LadPorts{0}{2}{1}{pon}{pon}{poff}{poff}
\LT{0}{2}{0}\LR{0}{2}{1}\LB{0}{2}{0}\LadDots{0}{2}{1}
\LadBase{0}{0}{1}\LadPorts{0}{0}{1}{poff}{poff}{pon}{pon}
\LT{0}{0}{0}\LR{0}{0}{0}\LB{0}{0}{0}\LadDots{0}{0}{1}
\SqLabels{2}\SqLabels{0}
\end{tikzpicture}
\caption{$(12,34)$: $\Lambda$}
\end{subfigure}\hfill
\begin{subfigure}{0.24\textwidth}
\centering
\begin{tikzpicture}[sq]
\LadBase{0}{2}{1}\LadPorts{0}{2}{1}{poff}{poff}{poff}{poff}
\LR{0}{2}{0}\LT{0}{2}{0}\LB{0}{2}{0}\LR{0}{2}{1}\LadDots{0}{2}{1}
\LadBase{0}{0}{1}\LadPorts{0}{0}{1}{pon}{pon}{pon}{pon}
\LR{0}{0}{0}\LR{0}{0}{1}\LadDots{0}{0}{1}
\SqLabels{2}\SqLabels{0}
\end{tikzpicture}
\caption{$(\emp,1234)$: $\lambda+2$}
\end{subfigure}\hfill
\begin{subfigure}{0.24\textwidth}
\centering
\begin{tikzpicture}[sq]
\LadBase{0}{2}{1}\LadPorts{0}{2}{1}{pon}{poff}{poff}{pon}
\LT{0}{2}{0}\LR{0}{2}{1}\LadDots{0}{2}{1}
\node[iso] at (0,2) {};
\LadBase{0}{0}{1}\LadPorts{0}{0}{1}{poff}{pon}{pon}{poff}
\LB{0}{0}{0}\LR{0}{0}{1}\LadDots{0}{0}{1}
\node[iso] at (0,1) {};
\SqLabels{2}\SqLabels{0}
\end{tikzpicture}
\caption{$(14,23)$: ${\ge}\,\lambda+2$}
\end{subfigure}
\caption{Joins for the four complementary pairs $(S,\bar S)$ of states of an unbalanced square whose heavy edges are the two vertical edges, with the sum of the local excesses of the two joins.}
\label{fig:square-pairs-overview}
\end{figure}

By Definition~\ref{def:tau-overview} and Lemma~\ref{lem:profile-overview}, the only regions that may require an additional allowance above the charged local excess are regions with four ports, namely ladders $L_r, r\ge2$ (including squares $L_2$), that are nonseparating.
Among these, the regions $R$ that may require an allowance above $\frac25|V(R)|$ are the unbalanced squares, described below, and ladders with large rung masses.

A square in a kernel is \emph{free} if it shares no edge with another short cycle.
A free square forms a region by itself.
In a square $R$, an \emph{opposite pair} is a pair of edges that form a perfect matching of $R$.
Suppose $\lambda$ is the sum of the two edge masses of one opposite pair, and $\Lambda$ is the mass sum of the other opposite pair, with $\lambda\leq\Lambda$.
We say the square is \emph{balanced} when $\Lambda-\lambda\le1$ and \emph{unbalanced} when $\Lambda-\lambda\ge2$.
In an unbalanced square, the two edges of the opposite pair with mass sum $\Lambda$ are called the \emph{heavy edges}, and the other two edges are called the \emph{light edges}.

In unbalanced free squares and ladders with large minimum rung mass, one complementary pair of states can have a much smaller pair sum than the others, and the allowance must be large enough to cover the gap to the second smallest pair sum.
For unbalanced squares, the local joins for the complementary pairs in Figure~\ref{fig:square-pairs-overview} illustrate that this gap can be at least 2.
Similar constructions for ladders illustrate that this gap can grow with the minimum mass of a rung (see Figure~\ref{appcopy:fig:zigzag} in Appendix~\ref{appcopy:sec:allowances}).

\section{The Other Tour}\label{sec:othertour}

We deal with unbalanced squares and these ladders with two types of reductions, \emph{compression} (Section~\ref{sec:compress}) and \emph{removal} (Section~\ref{sec:remove}).
In each case, we show that we can lift an even subgraph of the reduced graph to the original graph in a way that results in a saving that compensates for the additional cost for each of those regions.

\subsection{Compressible Regions}\label{sec:compress}

A free square is \emph{compressible} if it is unbalanced, nonseparating, and one of its heavy edges has mass $0$.
A ladder region $R=L_r$ with $r\geq 3$ is \emph{compressible} if it is nonseparating and every rung has mass at least $1$.
We write $\cC$ for the set of compressible regions.

Let $R=L_r$ be a compressible ladder region.
Recall that its rungs are numbered $1,\ldots,r$ along the ladder; this numbering may start at either end of $R$, and we fix one of the two choices.
The \emph{head} $H_R$ of $R$ is the subgraph induced by the endpoints of its first three rungs, and the \emph{end rungs} of $H_R$ are the first and third rungs.
If $R$ is a compressible square, then its \emph{head} is $H_R=R$ and its \emph{end rungs} are its heavy edges.

\begin{figure}[h]
\centering
\begin{tikzpicture}[scale=0.65,
  vx/.style={circle,fill=black,inner sep=1.2pt}]
\begin{scope}
\foreach \j in {0,...,2} {
  \node[vx] (t\j) at (\j*1.1,1) {};
  \node[vx] (b\j) at (\j*1.1,0) {};
  \draw (t\j)--(b\j);
}
\foreach \j/\k in {0/1,1/2} {\draw (t\j)--(t\k); \draw (b\j)--(b\k);}
\draw[gray] (t0)--++(-0.7,0.2); \draw[gray] (b0)--++(-0.7,-0.2);
\draw[gray] (t2)--++(0.7,0.2); \draw[gray] (b2)--++(0.7,-0.2);
\node at (1.1,-0.7) {\small the head of $L_r$, $r\ge3$};
\end{scope}
\draw[->,thick] (3.5,0.5)--(4.5,0.5);
\begin{scope}[xshift=6cm]
\node[vx,label=below:{\small$y_R$}] (x) at (0,0.5) {};
\node[vx,label=below:{\small$z_R$}] (y) at (1.4,0.5) {};
\draw[line width=1.2pt] (x)--(y) node[midway,above] {\small$0$};
\draw[gray] (x)--++(-0.7,0.7); \draw[gray] (x)--++(-0.7,-0.7);
\draw[gray] (y)--++(0.7,0.7); \draw[gray] (y)--++(0.7,-0.7);
\node at (0.7,-0.7) {\small the compressed edge};
\end{scope}
\end{tikzpicture}
\caption{Compressing the head of a compressible ladder.}
\label{fig:compress-overview}
\end{figure}
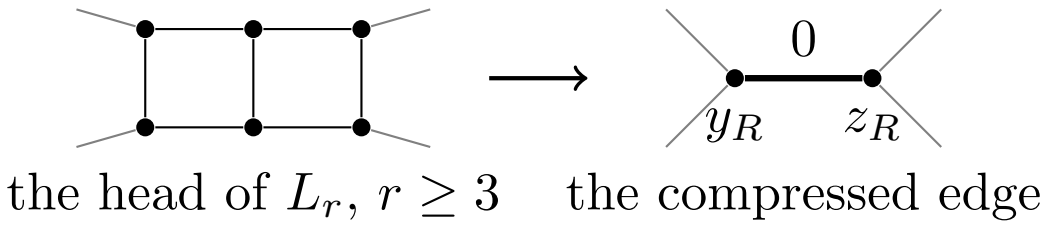

For $R\in\cC$, \emph{compressing} $R$ means contracting each of the two end rungs of $H_R$ into vertices $y_R,z_R$, deleting the other vertices and all remaining edges of $H_R$, and adding an edge of mass $0$ joining $y_R,z_R$ (Figure~\ref{fig:compress-overview}).
The vertices $y_R,z_R$ are the \emph{compressed vertices}, and the edge $e_R=y_Rz_R$ is the \emph{compressed edge} of $R$.
Compressing all $R\in\cC$ at once gives the \emph{compressed kernel} $K'$.
We write $k',s'$ for the number of vertices and the total mass of $K'$, respectively.

For each region $R$, let $g_R=\frac m2$ if $R$ is a compressible ladder with minimum rung mass $m$, $g_R=\frac12$ if $R$ is a compressible square, and $g_R=0$ otherwise, and let $g(K)=\sum_{R\in\cC}g_R$.
The following lemma says that an even subgraph $F'$ of $K'$ can be lifted to an even subgraph $F$ of $K$ with each compressible region $R$ contributing a saving of at least the guaranteed amount $g_R$ to the excess of $F$, relative to the excess bound $\frac{k}4+\frac{s}2+1$ of Theorem~\ref{thm:WYY-overview}.

\begin{lemma}\label{lem:lift-overview}
  Let $K$ be a kernel and let $K'$ be its compressed kernel. Then $K'$ is a kernel. Moreover, if $F'$ is an even subgraph of $K'$, then there is an even subgraph $F$ of $K$ with
  \[
 \big(\tfrac k4+\tfrac s2\big)-\exc(F)\ \ge\ \big(\tfrac{k'}4+\tfrac{s'}2\big)-\exc(F')
 +g(K) .
\]
Given $F'$, such an $F$ can be found in polynomial time.
\end{lemma}

\subsection{Removing Squares}\label{sec:remove}
Compression handles all ladders that may require an allowance $\alpha_R$ larger than $\frac25|V(R)|$, and the free unbalanced squares that are compressible.
However, for the free unbalanced squares whose heavy edges both have positive mass, compressing would not result in a guaranteed saving.
Instead, we \emph{remove} them: we delete an opposite pair of edges of the square, adjust the masses of nearby edges, and suppress the resulting degree-two vertices (Figure~\ref{fig:operations-overview}; see Appendix~\ref{app:square-removal} for details).

If there is a $3$-edge cut containing the light edges, then deleting the light edges would leave a bridge, which would always be omitted by an even subgraph of the reduced graph.
So in this case we delete the heavy edges and move their mass onto the edge $f$ of the cut (Figure~\ref{fig:operations-overview}(a)).
Otherwise, we delete the light edges and redistribute the heavy edge masses (Figure~\ref{fig:operations-overview}(b)).
In both cases, an even subgraph of the resulting graph can be lifted back to the original graph, resulting in a saving of at least $1$ relative to the excess bound.
The resulting graph may be disconnected and may contain massless digons, so it may no longer be a kernel, and we work with a more general class of graphs where each component is either a cycle or a bridgeless cubic graph.

\subsection{The Other Tour Bound}\label{sec:second-tour-overview}

We first compress all regions in $\cC$ to obtain the compressed kernel $K'$.
We then remove from $K'$ the free unbalanced squares of $K$ whose heavy edges both have positive mass, and apply a refinement of Theorem~\ref{thm:WYY-overview}.
Compressing regions may create new short cycles meeting these squares, but such cycles contain compressed vertices, and we keep track of them with the set of compressed edges, as follows.

\begin{figure}[t]
\centering
\captionsetup[subfigure]{font=small,skip=2pt}
\tikzset{
  op/.style={scale=0.53},
  ovx/.style={circle,fill=black,inner sep=1pt},
  side/.style={draw=gray!50,fill=gray!12}}
\newcommand{\OpSquare}{%
  \node[ovx,label={[inner sep=1pt]above:{\footnotesize$a$}}] (a) at (0,1.5) {};
  \node[ovx,label={[inner sep=1pt]below:{\footnotesize$b$}}] (b) at (0,0) {};
  \node[ovx,label={[inner sep=1pt]below:{\footnotesize$\vphantom{b}c$}}] (c) at (1.5,0) {};
  \node[ovx,label={[inner sep=1pt]above:{\footnotesize$d$}}] (d) at (1.5,1.5) {};}
\newcommand{\OpEnds}{%
  \node[ovx,label={[inner sep=1pt]left:{\footnotesize$a'$}}] (a1) at (-0.9,2.4) {};
  \node[ovx,label={[inner sep=1pt]left:{\footnotesize$b'$}}] (b1) at (-0.9,-0.9) {};
  \node[ovx,label={[inner sep=1pt]right:{\footnotesize$c'$}}] (c1) at (2.4,-0.9) {};
  \node[ovx,label={[inner sep=1pt]right:{\footnotesize$d'$}}] (d1) at (2.4,2.4) {};}
\newcommand{\OpEndsFlat}{%
  \node[ovx,label={[inner sep=1pt]left:{\footnotesize$a'$}}] (a1) at (-0.9,1.66) {};
  \node[ovx,label={[inner sep=1pt]left:{\footnotesize$b'$}}] (b1) at (-0.9,-0.16) {};
  \node[ovx,label={[inner sep=1pt]right:{\footnotesize$c'$}}] (c1) at (2.4,-0.16) {};
  \node[ovx,label={[inner sep=1pt]right:{\footnotesize$d'$}}] (d1) at (2.4,1.66) {};}
\newcommand{\OpSides}{%
  \draw[side] (-1.10,0.95) ellipse (0.72 and 1.85);
  \draw[side] (2.60,0.95) ellipse (0.72 and 1.85);
  \node[ovx] (f1) at (-0.95,2.5) {}; \node[ovx] (f2) at (2.45,2.5) {};}
\begin{subfigure}{0.49\textwidth}
\centering
\begin{tikzpicture}[op]
\path (0,-1.1) (0,2.75);
\begin{scope}[yshift=-0.2cm]
\OpSides
\begin{scope}[yshift=-0.35cm]
\OpSquare\OpEndsFlat
\end{scope}
\draw (a)--(b)--(c)--(d)--(a);
\draw[gray] (a)--(a1); \draw[gray] (b)--(b1);
\draw[gray] (c)--(c1); \draw[gray] (d)--(d1);
\draw (f1) to node[above,inner sep=2pt,overlay]{\scriptsize $f$} (f2);
\draw[->,thick] (3.45,0.95)--(3.95,0.95);
\begin{scope}[xshift=5.9cm]
\OpSides
\begin{scope}[yshift=-0.35cm]
\OpSquare\OpEndsFlat
\end{scope}
\draw (b)--(c) node[midway,above,inner sep=2pt]{\scriptsize$\mu_{ad}$};
\draw (d)--(a) node[midway,below,inner sep=2pt]{\scriptsize$\mu_{bc}$};
\draw[gray] (a)--(a1); \draw[gray] (b)--(b1);
\draw[gray] (c)--(c1); \draw[gray] (d)--(d1);
\draw (f1) to node[above,inner sep=2pt,overlay]{\scriptsize $\mu_f+\Lambda$} (f2);
\end{scope}
\end{scope}
\end{tikzpicture}
\caption{light edges in a $3$-edge cut}
\label{fig:keep-light-overview}
\end{subfigure}\hfill%
\begin{subfigure}{0.49\textwidth}
\centering
\begin{tikzpicture}[op]
\path (0,-1.1) (0,2.75);
\OpSquare\OpEnds
\draw (a)--(b)--(c)--(d)--(a);
\draw[gray] (a)--(a1); \draw[gray] (b)--(b1);
\draw[gray] (c)--(c1); \draw[gray] (d)--(d1);
\draw[->,thick] (3.0,0.9)--(3.7,0.9);
\begin{scope}[xshift=5.1cm]
\OpSquare\OpEnds
\draw (a)--(b) node[midway,left,inner sep=1pt]{\scriptsize$\mu''_{ab}$};
\draw (c)--(d) node[midway,right,inner sep=1pt]{\scriptsize$\mu''_{cd}$};
\draw[gray] (a)--(a1); \draw[gray] (b)--(b1);
\draw[gray] (c)--(c1); \draw[gray] (d)--(d1);
\end{scope}
\end{tikzpicture}
\caption{otherwise}
\label{fig:keep-heavy-overview}
\end{subfigure}
\caption{Removing a square $R=abcd$ with heavy edges $ab,cd$, drawn with distinct $a',b',c',d'$ that are endpoints of the four ports outside $R$.
On the right of each panel is the graph before suppression, with the new masses of the edges whose masses change.}
\label{fig:operations-overview}
\end{figure}
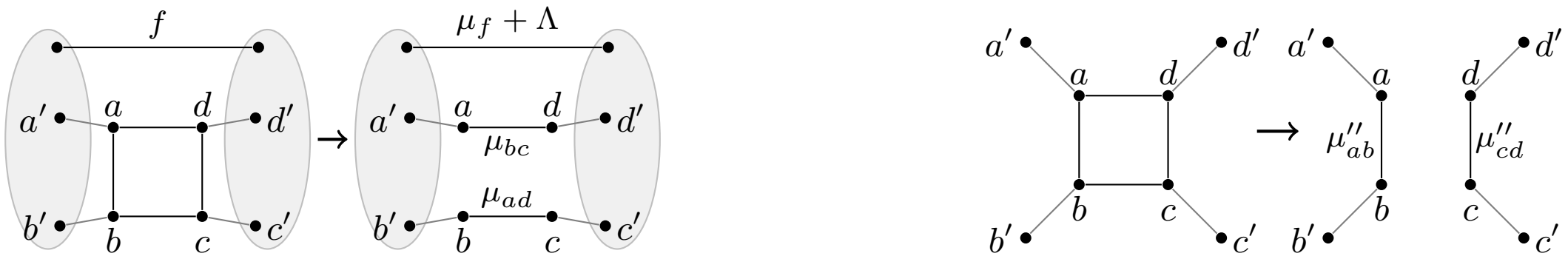

For a set $\mathcal S$ of (not necessarily free) vertex-disjoint unbalanced squares of a kernel $K$,
we say that a set $\mathcal T$ of edges of $K$ \emph{guards} $\mathcal S$ if no edge of $\mathcal T$ has an endpoint on a square of $\mathcal S$ and every short cycle not in $\mathcal S$ that meets a square of $\mathcal S$ contains an endpoint of an edge of $\mathcal T$.

For a kernel $K$, let $\Nsq(K)$ be the number of free unbalanced squares of $K$ whose heavy edges both have positive mass, and let $\Ndg(K)$ be the number of \emph{unit digons} of $K$ (digons whose edges both have mass one).

\begin{lemma}
\label{thm:S-overview}
Let $K$ be a kernel.
Let $\mathcal S$ be a nonempty set of vertex-disjoint unbalanced squares of $K$ whose heavy edges all have positive mass, and let $\mathcal T$ be a set of edges that guards $\mathcal S$.
Then there is an even subgraph $F$ of $K$ with
\[
 \exc(F)\le \tfrac14k+\tfrac12s+\tfrac14\big(1-|\mathcal S|+|\mathcal T|\big)+\tfrac12\Ndg(K) .
\]
Given $K$, $\mathcal S$, and $\mathcal T$, such an $F$ can be computed in polynomial time.
\end{lemma}
Roughly, removing a square and lifting an even subgraph back gives a saving of $1$ per square relative to the excess bound.
When there are no more squares to remove, the resulting graph may be disconnected and have massless digons.
Theorem~\ref{thm:WYY-overview} gives weaker bounds on such graphs, so we prove a refinement of Theorem~\ref{thm:WYY-overview} that handles massless digons, at a cost of $\frac12$ each, and otherwise gives an extra saving of $\frac12$ for each component unless it has a unit digon.
The unit digons that are present in $K$ are counted in $\Ndg(K)$.
The new unit digons are created by removing squares.
Some come from short cycles of $K$ meeting a square of $\mathcal S$, giving the $|\mathcal T|$ term, and in the other unit digons, both their edges contain edges from removed squares, and they are covered by the savings from removing those squares.

Applying Lemma~\ref{thm:S-overview} to the compressed kernel $K'$ of $K$ gives the following bound.
We define $W=\tfrac18\big(\Nsq(K)-|\cC|\big)+g(K)$ to represent the total net savings from removing squares and compressing regions.
\begin{proposition}\label{prop:compressed-overview}
There is a polynomial-time algorithm that, given $K$, computes an even subgraph $F_2$ of $K$ whose corresponding tour $U_2$ has $\ell(U_2)\le \tfrac32n-\tfrac14k-1-W+\tfrac12\Ndg(K)$.
\end{proposition}

\begin{proof}
Let $\mathcal S$ be the set of free unbalanced squares of $K$ whose heavy edges both have positive mass, so that $|\mathcal S|=\Nsq(K)$; note that these squares are also in $K'$ since they are not compressible.
Let $\mathcal T$ be the set of compressed edges, so that $|\mathcal T|=|\cC|$.
A short cycle of $K'$ that is not a short cycle of $K$ contains a compressed vertex, so $\mathcal T$ guards $\mathcal S$ in $K'$.

Put $d=|\mathcal S|-|\mathcal T|=\Nsq(K)-|\cC|$.
If $d\le0$, then we apply Theorem~\ref{thm:WYY-overview} to obtain an even subgraph $F'$ of $K'$ with $\exc(F')\le\frac{k'}4+\frac{s'}2+1\le\frac{k'}4+\frac{s'}2+1-\frac18d$.
If $d\ge1$, then $\mathcal S$ is nonempty, so by Lemma~\ref{thm:S-overview}, we obtain an even subgraph $F'$ of $K'$ with $\exc(F')\le\frac{k'}4+\frac{s'}2+\frac{1-d}4+\frac12\Ndg(K')$, where $\Ndg(K')=\Ndg(K)$ since compression creates no digons, and since $d\ge1$ we have $\frac14(1-d)\le1-\frac18d$.
So in both cases, we have $\exc(F')\le\frac{k'}4+\frac{s'}2+1-\frac18d+\frac12\Ndg(K)$, and Lemma~\ref{lem:lift-overview} lifts $F'$ to an even subgraph $F$ of $K$ with $\exc(F)\le\frac k4+\frac s2+1-W+\frac12\Ndg(K)$.
Taking $F_2=F$, Lemma~\ref{lem:excess-overview} gives a tour $U_2$ of length $n-2+\exc(F_2)$, which gives the bound of Proposition~\ref{prop:compressed-overview}.
\end{proof}

\section{Linking the Two Bounds}\label{sec:linkingtwo}
The explicit allowances $\alpha_R$ we use are defined as follows; they are values that arise from our proofs of the adequacy conditions \ref{ad:pointwise-overview} and~\ref{ad:pairsum-overview} on squares and ladders.
\begin{definition}\label{def:allowances-overview}
Let $R$ be a region of a kernel $K$.
If $R$ has at most three ports or $R$ is separating, then put $\alpha_R=\frac25|V(R)|$.
If $R$ is a nonseparating free square, put $\alpha_R=\frac85$ if $R$ is balanced and $\alpha_R=\frac95$ if $R$ is unbalanced.
If $R=L_r$, $r\ge3$, is a nonseparating ladder region with minimum rung mass $m$, put $\alpha_R=\max\{\frac{12}5,\min\{m+\frac{11}5,\frac{14}5\}\}$ if $r=3$ and $\alpha_R=\max\{\frac25|V(R)|,\min\{m+\frac{13}5,r+\frac35\}\}$ if $r\ge4$.
\end{definition}
\begin{lemma}\label{lem:allowances-adequate-overview}
The allowances in Definition~\ref{def:allowances-overview} are adequate.
\end{lemma}

The following inequality shows that the additional allowance beyond $\frac25k$ needed for the matching tour is at most $\frac85$ times the net savings obtained by compressing regions and removing squares in the other tour.
For example, a nonseparating free unbalanced square $R$ whose heavy edges both have positive mass contributes $\frac18$ to $W$ and has allowance $\frac95=\frac25\cdot4+\frac15$, so the additional allowance beyond $\frac25|V(R)|$ is $\frac15=\frac85\cdot\frac18$.

\begin{lemma}\label{lem:resource-overview}
Let $K$ be a kernel with $k$ vertices.
Let $\alpha_R$ be as in Definition~\ref{def:allowances-overview}, with $\alpha(K)=\sum_R\alpha_R$, and let $W$ be as in Proposition~\ref{prop:compressed-overview}.
Then $\alpha(K)\le \frac25k+\frac85W$.
\end{lemma}

Note that each unit digon in a kernel forces a tour to repeat an edge, unless the kernel has two vertices.
\begin{lemma}\label{lem:digonlb-overview}
Let $G$ be a simple $2$-connected subcubic graph on $n$ vertices and let $K$ be its kernel. If $K$ has at least two regions, then $n+\Ndg(K)\le\OPT(G)$.
\end{lemma}

We now combine the two tour bounds to obtain our main theorem.
\begin{proof}[Proof of Theorem~\ref{thm:main}]
If $K$ has one region, then $K$ has bounded pathwidth by Lemma~\ref{lem:regions-overview}, so we can find an optimal tour in polynomial time.
Assume that $K$ has at least two regions.
Let $U_1,U_2$ be the tours obtained from Propositions~\ref{prop:matching-overview} and~\ref{prop:compressed-overview}, respectively, using the allowances of Definition~\ref{def:allowances-overview}, so that $\ell(U_1)\le\OPT+\alpha(K)$ by Lemmas~\ref{lem:excess-overview} and~\ref{lem:allowances-adequate-overview}.
Using $-W\le\frac14k-\frac58\alpha(K)$ from Lemma~\ref{lem:resource-overview} and then $\Ndg(K)\le\OPT-n$ from Lemma~\ref{lem:digonlb-overview} and $n\le\OPT$, we have, from Proposition~\ref{prop:compressed-overview},
\[ \ell(U_2)\le \tfrac32n-\tfrac58\alpha(K)+\tfrac12\Ndg(K)
 \le n-\tfrac58\alpha(K)+\tfrac12\OPT
 \le \tfrac32\OPT-\tfrac58\alpha(K).\]
Hence,
\begin{align*}
 13\min\bigl\{\ell(U_1),\ell(U_2)\bigr\}&\le 5\ell(U_1)+8\ell(U_2)\\
 &\le 5\bigl(\OPT+\alpha(K)\bigr)+8\bigl(\tfrac32\OPT-\tfrac58\alpha(K)\bigr)\\
 &=17\OPT.
\end{align*}
Dividing by $13$ gives Theorem~\ref{thm:main}.
\end{proof}

\paragraph{Acknowledgments.}
Large Language Models (ChatGPT, Claude) were used extensively throughout this work.
The authors prompted LLMs with a few initial ideas and worked interactively to improve the approximation ratio below $\frac43$.
When these ideas did not work, the authors repeatedly prompted LLMs to come up with new approaches and to keep trying to improve the ratio. An LLM found a $(\frac43-\frac{2}{753})$-approximation algorithm after a few dozen attempts.
The authors continued prompting LLMs to improve the ratio further, which the LLMs did in very small decrements until the ratio reached $\frac{17}{13}$ after about two hundred iterations.
The LLMs drafted and simplified the proofs over many more iterations.
The authors then worked to understand the proofs and further simplified, rewrote, and edited the draft with the help of LLMs.
Youngho Yoo was partially supported by NSF Grants DMS-2553972 and DMS-2646305.

\bibliographystyle{splncs04}
\bibliography{references}

\clearpage
\appendix
\renewcommand{\theHsection}{appendix.\Alph{section}}

\newcommand{\AppTocSec}[1]{\par\smallskip\noindent\makebox[2em][l]{\ref{#1}}\nameref{#1}\dotfill\pageref{#1}}
\newcommand{\AppTocSub}[1]{\par\noindent\hspace*{2em}\makebox[2.5em][l]{\ref{#1}}\nameref{#1}\dotfill\pageref{#1}}
\newenvironment{restated}[2][Lemma]{\trivlist\item[\hskip\labelsep{\bfseries #1~\ref{#2}.}]\itshape\ignorespaces}{\endtrivlist}
\noindent\textbf{Contents of the Appendix}
\AppTocSec{appcopy:sec:prelim}
\AppTocSec{appcopy:sec:matching}
\AppTocSub{appcopy:sec:proof-regions}
\AppTocSub{appcopy:sec:matching-gadgets}
\AppTocSub{appcopy:sec:matching-profiles}
\AppTocSub{appcopy:sec:global}
\AppTocSec{appcopy:sec:compressed}
\AppTocSub{appcopy:sec:compression}
\AppTocSub{appcopy:sec:headcovers}
\AppTocSub{appcopy:sec:lifting}
\AppTocSec{app:induction}
\AppTocSub{app:square-removal}
\AppTocSub{app:budget}
\AppTocSub{app:closing}
\AppTocSec{appcopy:sec:proof}
\AppTocSub{appcopy:sec:allowances}
\AppTocSub{appcopy:sec:main-proof}
\AppTocSub{appcopy:sec:proof-digonlb}
\par\bigskip

\section{Additional Preliminaries}\label{appcopy:sec:prelim}

We use the definitions and notation of the main text.
Graphs may have loops and parallel edges; a graph with neither is \emph{simple}.
For a vertex set $A$ in a graph $H$, $\delta(A)$ is the set of edges in $H$ with exactly one endpoint in $A$; if $\emp \neq A$ and $A \neq V(H)$, then $\delta(A)$ is an \emph{edge cut} with \emph{shores} $A$ and $V(H)\setminus A$.
The edges of $\delta(A)$ are also called the \emph{ports} of $A$ (and of the induced subgraph $H[A]$); the endpoint of a port in $A$ is its \emph{inner end} and the other endpoint its \emph{outer end}.
A \emph{state} of an induced subgraph is a set of an even number of its ports.
A \emph{$j$-edge cut} is an edge cut with $j$ edges.
A graph is \emph{$j$-edge-connected} if every edge cut has at least $j$ edges, and \emph{$2$-connected} if it is connected, has at least three vertices, and has no cut vertex.

We write $A\triangle B$ for the symmetric difference of sets $A$ and $B$.
For a graph $H$, if $J$ is a $T$-join of $H$ and $J'$ is a $T'$-join of $H$, then $J\triangle J'$ is a $(T\triangle T')$-join of $H$.
Moreover, if $J$ is a $T$-join of $H$ and $\delta(A)$ is an edge cut, then $|J\cap\delta(A)|\equiv|T\cap A|\pmod2$.

The \emph{expansion} of a kernel $K$ is the graph $G$ obtained by expanding each edge $e$ into a path of length $\mu_e+1$; since $K$ has no massless digons, $G$ is simple.
The \emph{structural excess} of an even subgraph $F$ of $K$ is $\varepsilon(F)=i(F)+2c(F)$, so $\exc(F)=\varepsilon(F)+\mu(K\setminus F)$.
We say that $F$ \emph{omits} the edges of $K$ not in $F$, and call $\mu(K\setminus F)$ its \emph{omitted mass}.

\begin{figure}[t]
\centering\scriptsize
\begin{tikzpicture}[scale=0.9,
  vx/.style={circle,fill=black,inner sep=1.3pt}]
\foreach \j in {1,...,5} {
  \node[vx,label=above:{\small$t_{\j}$}] (t\j) at (\j*1.6-1.6,1.2) {};
  \node[vx,label=below:{\small$b_{\j}$}] (b\j) at (\j*1.6-1.6,0) {};
  \draw (t\j)--(b\j);
}
\foreach \j/\k in {1/2,2/3,3/4,4/5} {
  \draw (t\j)--(t\k) node[midway,above] {\small$T_{\j}$};
  \draw (b\j)--(b\k) node[midway,below] {\small$B_{\j}$};
}
\draw[gray,dashed] (t1)--++(-0.8,0) node[left,black] {\small port $1$};
\draw[gray,dashed] (b1)--++(-0.8,0) node[left,black] {\small port $2$};
\draw[gray,dashed] (t5)--++(0.8,0) node[right,black] {\small port $3$};
\draw[gray,dashed] (b5)--++(0.8,0) node[right,black] {\small port $4$};
\end{tikzpicture}
\caption{The ladder $L_5$.
As a region of a kernel it has four ports, one at each corner, numbered $1,2,3,4$ as shown: the \emph{left ports} $1,2$ and the \emph{right ports} $3,4$.}
\label{appcopy:fig:ladder}
\end{figure}
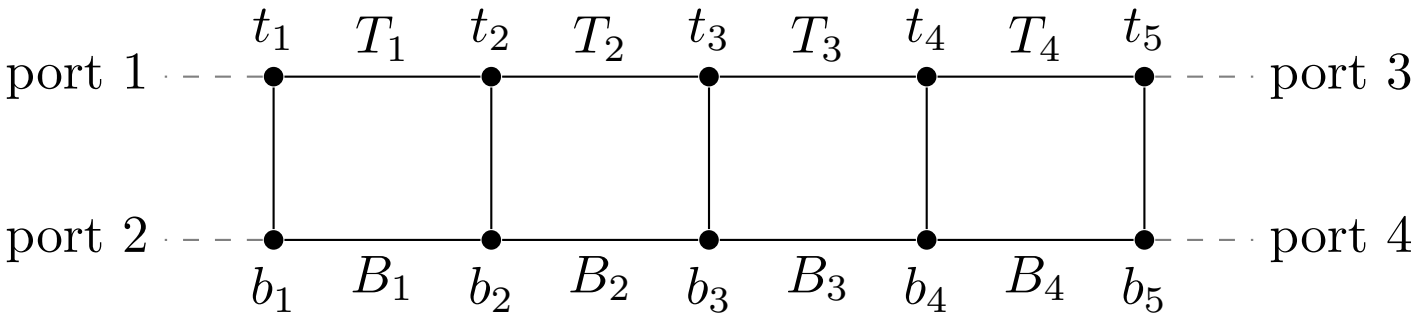

For a region $R$, we write $|R|$ for its number of vertices.
For $r\ge2$, the \emph{ladder} $L_r$ is the graph consisting of two paths $t_1t_2\cdots t_r$ and $b_1b_2\cdots b_r$ together with the edges $t_jb_j$; see Figure~\ref{appcopy:fig:ladder}.
For $j=1,\ldots,r$, the \emph{$j$-th column} consists of the \emph{top vertex} $t_j$ and the \emph{bottom vertex} $b_j$, and \emph{rung} $t_jb_j$.
The \emph{top rails} and \emph{bottom rails} are the edges $T_j=t_jt_{j+1}$, and $B_j=b_jb_{j+1}$ ($1\le j\le r-1$), respectively.
The \emph{corners} of $L_r$ are the four vertices $t_1,b_1,t_r,b_r$.
Note that $L_2$ is a square.
If a region is a ladder, then it has exactly four ports, one at each corner; we call its \emph{left ports} $1,2$ (at $t_1,b_1$) and \emph{right ports} $3,4$ (at $t_r,b_r$), as in Figure~\ref{appcopy:fig:ladder}.

Let $S$ be a state of a region $R$, and let $J$ be a $T_S$-join of $R$.
Each vertex of $R$ has degree $0$ or $2$ in $J\cup S$.
We write $\deg_S(v)$ for the number of ports in $S$ incident to $v$, so that
\[
 i_S(J)=\bigl|\{v\in V(R):\deg_J(v)+\deg_S(v)=0\}\bigr|,
\]
and we call the vertices counted by $i_S(J)$ the \emph{isolated} vertices of $J$.
Define $\varepsilon_S(J)=i_S(J)+2c(J)$, so that $\exc_{R,S}(J)=\varepsilon_S(J)+\mu(R\setminus J)$.
Note that $i_S(J)$ (and hence $\varepsilon_S(J)$) depend on $S$, not only on $T_S$.
A $T_S$-join attaining $\exc(R,S)$ is a \emph{minimum-excess join} of $(R,S)$.

\section{Omitted Proofs from Section~\ref{sec:outlineshortcycles}}\label{appcopy:sec:matching}

\subsection{Proof of Lemma~\ref{lem:regions-overview}}\label{appcopy:sec:proof-regions}
\begin{restated}{lem:regions-overview}
Let $K$ be a kernel.
Then every region has at most four ports, and a region with four ports is a ladder $L_r$ ($r\ge2$) with one port incident to each of the four corners.
Moreover, each region has pathwidth at most 5.
\end{restated}

\begin{proof}
For a subgraph $X$ of $K$ let $\nu(X)=3|V(X)|-2|E(X)|$, which is equal to the number of edge ends at vertices of $X$ that do not belong to edges of $X$.
For a region $R$, $\nu(R)$ is its number of ports.
If $R$ is a singleton region, then it has three ports.
Otherwise, $R$ is the union of the short cycles in it together with the remaining edges of $K$ between its vertices, each of which lowers $\nu$ by two.
Order the short cycles in $R$ as $C_1,C_2,\dots$ so that each $C_j$ meets $X_{j-1}=C_1\cup \cdots \cup C_{j-1}$; this is possible because the union of $C_1,C_2,\dots$ is connected.
Since $K$ is cubic, $C_j$ has at least one edge in $X_{j-1}$, so it has $\ell\leq 3$ edges not in $X_{j-1}$.
These $\ell$ edges form $t\in\{0,1,2\}$ paths whose endpoints are in $X_{j-1}$ and whose internal vertices are not in $X_{j-1}$.
So $C_j$ has $\ell-t$ new vertices, and
\[
 \nu(X_j)-\nu(X_{j-1})=3(\ell-t)-2\ell=\ell-3t\le0,
\]
where the last inequality holds because $\ell\le3$ and, if $t=0$, then $C_j$ lies in $X_{j-1}$ and $\ell=0$.
Equality holds only if $\ell=t=0$ or $(t,\ell)=(1,3)$.
Thus $\nu(R)\le\nu(C_1)\le4$, since $C_1$ is short.

If $R$ has four ports, equality holds throughout: $C_1$ is a square, $R$ has no edges not in the cycles $C_j$, and each $C_j$ either lies in $X_{j-1}$ or adds a path of three edges between the endpoints of an edge $xy$ of $X_{j-1}$ with $x$ and $y$ of degree two in $X_{j-1}$.
In $L_2$ every edge is of this kind, and in $L_r$ with $r\ge3$ only the two end rungs are; adding such a path to $L_r$ gives $L_{r+1}$.
Hence $R$ is a ladder with its ports at its corners.

Moreover, this construction shows that each region has pathwidth at most $5$: at each step, at most four vertices have an edge not yet added, and a new short cycle adds at most two vertices.
\end{proof}

\begin{remark}\label{appcopy:rem:dp}
Since every region has pathwidth at most $5$, minimum local excess problems on a region can be solved by dynamic programming in time linear in $|R|$.
\end{remark}

\subsection{Proof of Lemma~\ref{lem:gadget}}\label{appcopy:sec:matching-gadgets}
\begin{restated}{lem:gadget}
Every profile of a region with at most three ports is realizable.
A profile of a region with four ports is realizable if and only if the minimum of its four pair sums is attained at least twice.
Every realizable profile has a gadget with at most six vertices, which can be constructed in polynomial time.
\end{restated}

Let $D$ be a graph with edge costs, where $\ell$ vertices of $D$ are designated as \emph{terminals} and named $1,\dots,\ell$, and let $c_D$ be a constant associated with $D$.
The \emph{normalized cost} of a matching of $D$ is $c_D$ plus the sum of its edge costs.
For a set $S$ of terminals, call the terminals in $S$ \emph{present} and the others \emph{absent}.
A \emph{profile} on the terminals is a function $p$ that assigns a number $p(S)$ to every even set $S$ of terminals.
Recall that $D(S)$ is the graph obtained from $D$ by deleting the absent terminals.
We say that $D$ \emph{realizes} a profile $p$ if for every even set $S$ of terminals, $p(S)$ equals the minimum normalized cost of a perfect matching of $D(S)$.
We then call $D$ a \emph{gadget} for $p$.

For a profile $p$ on four terminals, the complementary pairs $(S,\bar S)$ are $(\emp,1234)$, $(12,34)$, $(13,24)$, $(14,23)$.

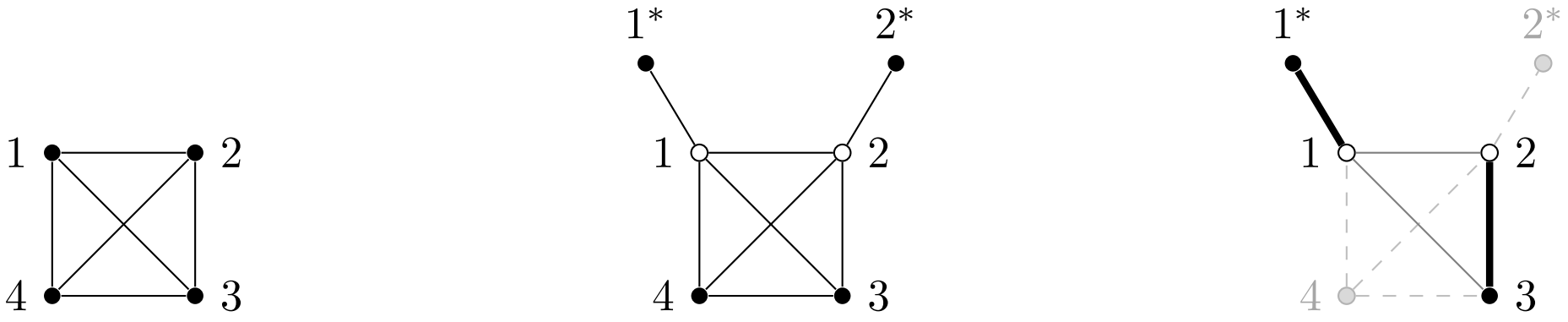
\begin{figure}[t]\small
\centering
\tikzset{
  gd/.style={scale=0.7},
  vx/.style={circle,fill=black,inner sep=1.3pt},
  ivx/.style={circle,draw=black,fill=white,inner sep=1.3pt},
  gvx/.style={circle,draw=gray!60,fill=gray!30,inner sep=1.3pt}}
\begin{subfigure}{0.3\textwidth}
\centering
\begin{tikzpicture}[gd]
\node[vx,label=left:{$1$}] (a1) at (0,1.6) {};
\node[vx,label=right:{$2$}] (a2) at (1.6,1.6) {};
\node[vx,label=right:{$3$}] (a3) at (1.6,0) {};
\node[vx,label=left:{$4$}] (a4) at (0,0) {};
\draw (a1)--(a2)--(a3)--(a4)--(a1) (a1)--(a3) (a2)--(a4);
\path (0.8,3.1);
\end{tikzpicture}
\caption{$D_{p^A}$}
\end{subfigure}
\begin{subfigure}{0.3\textwidth}
\centering
\begin{tikzpicture}[gd]
\node[ivx,label=left:{$1$}] (b1) at (0,1.6) {};
\node[ivx,label=right:{$2$}] (b2) at (1.6,1.6) {};
\node[vx,label=right:{$3$}] (b3) at (1.6,0) {};
\node[vx,label=left:{$4$}] (b4) at (0,0) {};
\node[vx,label=above:{$1^*$}] (b1s) at (-0.6,2.6) {};
\node[vx,label=above:{$2^*$}] (b2s) at (2.2,2.6) {};
\draw (b1)--(b2)--(b3)--(b4)--(b1) (b1)--(b3) (b2)--(b4);
\draw (b1)--(b1s);
\draw (b2)--(b2s);
\end{tikzpicture}
\caption{gadget $D$ for $p$}
\end{subfigure}
\begin{subfigure}{0.3\textwidth}
\centering
\begin{tikzpicture}[gd]
\node[ivx,label=left:{$1$}] (c1) at (0,1.6) {};
\node[ivx,label=right:{$2$}] (c2) at (1.6,1.6) {};
\node[vx,label=right:{$3$}] (c3) at (1.6,0) {};
\node[gvx,label={[gray!70]left:{$4$}}] (c4) at (0,0) {};
\node[vx,label=above:{$1^*$}] (c1s) at (-0.6,2.6) {};
\node[gvx,label={[gray!70]above:{$2^*$}}] (c2s) at (2.2,2.6) {};
\draw[gray!50,dashed] (c4)--(c1) (c4)--(c2) (c4)--(c3) (c2)--(c2s);
\draw[gray] (c1)--(c2) (c1)--(c3);
\draw[line width=1.6pt] (c1)--(c1s);
\draw[line width=1.6pt] (c2)--(c3);
\end{tikzpicture}
\caption{state $\{1,3\}$}
\end{subfigure}
\caption{The gadget of Lemma~\ref{lem:gadget} when $A=\{1,2\}$; absent terminals are gray, with their edges dashed.
(a) The gadget $D_{p^A}$, which realizes the toggled profile $p^A$.
(b) The gadget $D$: vertices $1,2$ become internal (white), and new terminals $1^*,2^*$ are attached by edges of cost $0$.
(c) In state $\{1,3\}$ of $p$, the edge $11^*$ is forced and $2$ must be matched inside, so $D_{p^A}$ is left with $\{1,3\}\triangle A=\{2,3\}$, and the cheapest matching (thick) gives $p^A(23)=p(13)$.}
\label{appcopy:fig:gadget}
\end{figure}

\begin{proof}[Proof of Lemma~\ref{lem:gadget}]
For a profile $p$ on at most four terminals, let $D_p$ be the complete graph on the terminals with edge costs $p(ij)-p(\emp)$ and constant $c_{D_p}=p(\emp)$.
With no terminal present the empty matching has normalized cost $c_{D_p}=p(\emp)$, and with exactly $i,j$ present the edge $ij$ has normalized cost $c_{D_p}+(p(ij)-p(\emp))=p(ij)$.
If $p$ has at most three terminals, these are all the states, so $D_p$ realizes $p$.

Suppose $p$ has four terminals.
Then there is one more state $S=1234$, and $D_p(1234)$ has three perfect matchings, $\{12,34\}$, $\{13,24\}$, $\{14,23\}$.
The matching $\{ij,kl\}$ has normalized cost
\[
c_{D_p}+(p(ij)-p(\emp))+(p(kl)-p(\emp))=p(ij)+p(kl)-p(\emp),
\]
so the minimum normalized cost of a perfect matching of $D_p(1234)$ is the minimum of these three values.
This minimum equals $p(1234)$ if and only if $p(\emp)+p(1234)=\min\{p(12)+p(34),p(13)+p(24),p(14)+p(23)\}$.
In other words, $D_p$ realizes $p$ if and only if the minimum of its four pair sums is attained by the pair $(\emp,1234)$ and at least one other pair.

Suppose the minimum of the four pair sums of $p$ is attained at least twice.
The pair $(\emp,1234)$ need not attain the minimum pair sum, but we can make it so by toggling, as follows.
Choose a complementary pair $(A,\bar A)$ minimizing the pair sum of $p$, with $|A|\le2$, and put $p^A(X)=p(X\triangle A)$ (we say $p^A$ is $p$ \emph{toggled} at $A$).
Since toggling permutes the pair sums, $p^A(\emp)+p^A(1234)=p(A)+p(\bar A)$ is the minimum, and by hypothesis another pair attains it too. Therefore $D_{p^A}$ realizes $p^A$.

Let $D$ be obtained from $D_{p^A}$ by adding, for each $i\in A$, a new vertex $i^*$ and an edge $ii^*$ of cost $0$ (see Figure~\ref{appcopy:fig:gadget}), with the same constant $c_D=c_{D_{p^A}}=p^A(\emp)=p(A)$.
The terminals of $D$ are $i^*$ for $i\in A$, playing the role of terminal $i$, and $i$ for $i\notin A$.
Let $S$ be an even set of terminals of $D$, viewed as a subset of $\{1,2,3,4\}$.
For $i\in A$, the pendant edge $ii^*$ flips whether $i$ is present in $D_{p^A}$.
If $i\in S$, then $i^*$ is present and must be matched to $i$, so $i$ is not available in $D_{p^A}$.
If $i\notin S$, then $i^*$ is deleted, and $i$ must be matched in $D_{p^A}$. So the perfect matchings of $D(S)$ correspond, at equal normalized cost, to the perfect matchings of $D_{p^A}(S\triangle A)$.
Hence their minimum normalized cost is $p^A(S\triangle A)=p(S)$, and $D$ realizes $p$.
Finally, $D$ has $4+|A|\le 6$ vertices.

Conversely, a realizable profile on four terminals has its minimum pair sum attained at least twice, as shown in Section~\ref{sec:matchgadget}.
\end{proof}

\subsection{Proof of Lemma~\ref{lem:charged-overview}}\label{appcopy:sec:matching-profiles}
\begin{restated}{lem:charged-overview}
Let $K$ be a kernel and let $F$ be an even subgraph of $K$.
For each region $R$ of $K$, let $S_R$ be the set of ports of $R$ in $F$, and let $J_R=F\cap E(R)$.
Suppose that each $J_R$ is a minimum-excess $T_{S_R}$-join of $R$.
Then,
\[
 \exc(F)\le\sum_R\exc^+(R,S_R)+\mu(E_\partial\setminus F).
\]
\end{restated}

For each region $R$, state $S$ of $R$, and a $T_S$-join $J$ of $R$, we assign to each open path $P$ of $J$ a \emph{toll}
\[
 \tau(P)=\begin{cases}
  \frac25 & \text{if $P$ is a single vertex},\\[2pt]
  \frac45 & \text{if the two endpoints of $P$ are distinct and joined by an edge of $R$},\\[2pt]
  \frac65 & \text{if the two endpoints of $P$ are at distance two in $R$},\\[2pt]
  \frac85 & \text{otherwise}.
 \end{cases}
\]

\begin{lemma}\label{appcopy:lem:crossing}
Let $K$ be a kernel and $F$ an even subgraph of $K$.
For each region $R$ of $K$, let $S_R$ be the set of ports of $R$ in $F$, and let $J_R=F\cap E(R)$; then $J_R$ is a $T_{S_R}$-join of $R$.
Then
\[
\exc(F)\le\sum_R\Big(\exc_{R,S_R}(J_R)
+\sum_{P}\tau(P)\Big)+\mu(E_\partial\setminus F),
\]
where the outer sum is over all regions $R$ of $K$ and the inner sum over the open paths $P$ of $J_R$.
\end{lemma}

\begin{proof}
Isolated vertices and omitted masses are counted exactly on both sides, and the cycles of $F$ inside one region are counted in $\exc_{R,S_R}(J_R)$.
Let $C$ be a cycle of $F$ that does not lie inside one region.
Then $C$ is the edge-disjoint union of $r\geq 2$ open paths $P_1,\dots,P_r$ of the joins $J_R$ and $r$ ports $e_1,\dots,e_r$, alternating along $C$.
It suffices to show that $\sum_i\tau(P_i)\ge2$, the contribution of $C$ to $\exc(F)$.
If some $P_i$ has toll $\frac85$, then this holds since every toll is at least $\frac25$.
Otherwise, let $P_i'$ be a shortest path between the endpoints of $P_i$ in its region, so that $\tau(P_i)=\frac25|V(P_i')|$.
Replacing each $P_i$ by $P_i'$ in $C$ gives a closed walk $C'$ in $K$ with $\sum_i|V(P_i')|$ edges.
The port $e_1$ occurs in $C'$ exactly once, since the paths $P_i'$ lie inside regions.
So $C'-e_1$ contains a path between the endpoints of $e_1$, which together with $e_1$ forms a cycle of $K$ with at most $\sum_i|V(P_i')|$ edges.
This cycle contains the port $e_1$, so it meets two regions, and since every short cycle lies inside one region, this cycle has length at least five.
Hence $5\leq\sum_i|V(P_i')|=\sum_i\frac52\tau(P_i)$, and $\sum_i\tau(P_i)\ge2$.
\end{proof}

Recall the charge $\ch_R(S)$ of a state $S$ of a region $R$ from Section~\ref{sec:charges-overview}.
Note that $\ch_R(S)\le\frac25|R|$ for every state $S$. Furthermore, if $R$ has four ports, then the charges of a state and of its complement sum to at most $\frac{16}5$ (if one of them is empty, the other has charge at most $\frac{16}5$; otherwise both have two ports and charge at most $\frac85$).

\begin{proof}[Proof of Lemma~\ref{lem:charged-overview}]
Let $S$ be a state of a region $R$.
If $|S|=2$, every $T_S$-join of $R$ has exactly one open path and its toll is $\ch_R(S)$.
If $|S|=4$, then a $T_S$-join of $R$ has two vertex-disjoint open paths and, regardless of how they pair the four ports, each path has toll at most $\frac85$, and the two paths together have toll at most $\frac25$ per vertex of $R$.
So their total toll is at most $\ch_R(S)=\min\{\frac25|R|,\frac{16}5\}$.
Hence, for all states $S$ and for every $T_S$-join $J$ of $R$, we have $\sum_P\tau(P)\le\ch_R(S)$, where the sum is over the open paths $P$ of $J$.
Combined with Lemma~\ref{appcopy:lem:crossing}, this proves Lemma~\ref{lem:charged-overview}.
\end{proof}

\subsection{Proof of Lemma~\ref{lem:profile-overview}}\label{appcopy:sec:global}
\begin{restated}{lem:profile-overview}
If $\alpha_R$ is an adequate allowance for a region $R$, then there is a realizable profile $p_R$ such that
$\exc^+(R,S)\le p_R(S)\le \exc(R,S)+\alpha_R$
for every valid state $S$ of $R$.
Such a profile $p_R$ can be found in polynomial time.
\end{restated}

Let $R$ be a separating region.
Since $K$ is bridgeless, $K-V(R)$ has exactly two components, each containing the outer ends of two ports of $R$.
The two ports to one component form a $2$-edge cut of $K$, so every even subgraph of $K$ uses both or neither of them.
Hence a state with exactly one port to each component is invalid.
Every other state $S$ of $R$ is valid.
The same argument shows that every state of a nonseparating region with four ports is valid, since both $R$ and $K-V(R)$ are connected.
Similarly, every state of a region with at most three ports is valid.

\begin{proof}[Proof of Lemma~\ref{lem:profile-overview}]
Define the profile $p_R$ as follows.
\begin{enumerate}
\item If $R$ has at most three ports: $p_R=\exc^+(R,\cdot)$.
\item If $R$ is a separating region: $p_R=\exc^+(R,\cdot)$ on the valid states and $p_R=0$ on the four invalid states.
\item Otherwise ($R$ has four ports and is a nonseparating region): let $(A,\bar A)$ be a complementary pair with the smallest charged pair sum, so $\exc^+(R,A)+\exc^+(R,\bar A)=\sigma^+_1(R)$.
Let $p_R(S)=\exc^+(R,S)$ for all $S\neq A,\bar A$.
For $S=A,\bar A$, raise the values of $\exc^+(R,S)$ so that $p_R(A)+p_R(\bar A)=\sigma^+_2(R)$, raising each $p_R(S)$ by at most its \emph{headroom}
\[
 h(S)=\exc(R,S)+\alpha_R-\exc^+(R,S),
\]
the most it can be raised without exceeding $\exc(R,S)+\alpha_R$.
\end{enumerate}
In case~2, number the ports so that ports $1,2$ lead to one component of $K-V(R)$ and ports $3,4$ to the other.
The invalid states are then $13,24,14,23$, so the pairs $(13,24)$ and $(14,23)$ both have pair sum $0$.
Since $\exc^+\ge0$, the other two pairs, $(\emp,1234)$ and $(12,34)$, have pair sum at least $0$. Hence the minimum pair sum $0$ is attained at least twice, and $p_R$ is realizable by Lemma~\ref{lem:gadget}.

In case~3, the pair sum of $(A,\bar A)$ must be raised by $\sigma^+_2(R)-\sigma^+_1(R)$, and the headrooms leave enough room for this.
By~\ref{ad:pointwise-overview}, $h(A)\ge0$ and $h(\bar A)\ge0$.
Since $\exc(R,A)+\exc(R,\bar A)\ge\sigma_1(R)$ by the definition of $\sigma_1(R)$, condition~\ref{ad:pairsum-overview} gives
\begin{align*}
 h(A)+h(\bar A)&=\exc(R,A)+\exc(R,\bar A)+2\alpha_R-\sigma^+_1(R)\\
 &\ge\sigma_1(R)+2\alpha_R-\sigma^+_1(R)\\
 &\ge\sigma^+_2(R)-\sigma^+_1(R).
\end{align*}
Since realizability depends only on pair sums, it does not matter how much each $\exc^+(R,A),\exc^+(R,\bar A)$ is raised to obtain $p_R(A),p_R(\bar A)$, as long as the total amount raised is $\sigma_2^+(R)-\sigma_1^+(R)$ and each is raised by at most its headroom.
Raising these two values changes no other pair sum, since each state lies in exactly one complementary pair.
So afterwards $(A,\bar A)$ and a pair with charged pair sum $\sigma^+_2(R)$ both have pair sum $\sigma^+_2(R)$, and no pair has a smaller one, so the minimum is attained at least twice.
\end{proof}

\section{Proof of Lemma~\ref{lem:lift-overview}}\label{appcopy:sec:compressed}

Let $K$ be a kernel, $\cC$ its set of compressible regions, and $K'$ its compressed kernel.
Appendix~\ref{appcopy:sec:compression} shows that $K'$ is a kernel, Appendix~\ref{appcopy:sec:headcovers} shows how to undo a compression step, and Appendix~\ref{appcopy:sec:lifting} uses them to lift an even subgraph of $K'$ into one of $K$ with a guaranteed saving for each compressed region, proving Lemma~\ref{lem:lift-overview}.

\subsection{Compressed Kernel}\label{appcopy:sec:compression}
Recall the head $H_R$ of a compressible region $R$ and its end rungs from Section~\ref{sec:compress}.
If $R=L_r$ is a compressible ladder, we index its columns by the numbering of its rungs fixed there, so that $H_R$ consists of columns $1,2,3$ and its end rungs are $t_1b_1$ and $t_3b_3$.
If $R=abcd$ is a compressible square, we label it so that $ab,cd$ are its heavy edges and $\mu_{cd}=0$.
Its opposite pair sums are $\lambda=\mu_{bc}+\mu_{da}$ and $\Lambda=\mu_{ab}+\mu_{cd}=\mu_{ab}\ge\lambda+2$.

The compressed kernel $K'$ is clearly cubic and has nonnegative integer edge masses.
The head $H_R$ has exactly four ports in $K$, one at each endpoint of its end rungs, since every other vertex of $H_R$ has all three of its edges in $H_R$.
Each port of $H_R$ is kept with its mass, and its inner end becomes $y_R$ or $z_R$; so the edges of $K'$ at $y_R$ (resp.\ $z_R$) other than $e_R$ are the two ports of $H_R$ at the endpoints of the corresponding end rung.
If $R$ is a square, or a ladder $L_3$ (so that $H_R=R$), the ports of $H_R$ are the ports of $R$.
If $R=L_r$ with $r\ge4$, the ports of $H_R$ at column $1$ are ports of $R$, but those at column $3$ are the two rails of $R$ joining columns $3$ and $4$, which are not ports of $R$.
Note that $k'=k-\sum_{R\in\cC}(|H_R|-2)$ and $s'=s-\sum_{R\in\cC}\mu(H_R)$.

\begin{lemma}\label{appcopy:lem:valid}
The graph $K'$ is a kernel, and every digon of $K'$ is a digon of $K$ with the same masses.
\end{lemma}

\begin{proof}
To show that $K'$ is a kernel, we show that $K'$ is connected, bridgeless, loopless, and has no massless digon.

Let $R\in\cC$, let $xy$ be an end rung of its head that is also an end rung of $R$, and let $x',y'$ be the outer ends of their ports.
If $x'=y'$ or $x'y'\in E(K)$ there would be a triangle or square through $xy$ leaving $R$, contradicting the definition of regions.
Thus
\begin{equation}\label{appcopy:eq:port-endpoints}
 \text{$x',y'$ are not adjacent in $K$ and remain distinct vertices in $K'$.}
\end{equation}
The only other end rung of a head is the rung in column $3$ of a ladder $R=L_r$ with $r\ge4$, whose ports of $H_R$ go to the two vertices of column $4$ of $R$, which is outside the head.

No edge of $K$ outside a head joins two vertices inside one head by the definitions of ladder regions and free squares.
So $K'$ is loopless, and no port of a head is parallel to a compressed edge.
If two ports of heads are parallel in $K'$, then they join two compressed vertices of distinct regions, contradicting~\eqref{appcopy:eq:port-endpoints}, so there are no new digons.
Hence every digon of $K'$ is a digon of $K$ with the same masses, so $K'$ has no massless digon.

If $e$ is an edge of $K'$ that is not a compressed edge, then $e$ is an edge of $K$, so it lies on a cycle of $K$, which corresponds to a closed walk of $K'$ using $e$ once.
So $e$ lies on a cycle of $K'$.
If $e=e_R$ is a compressed edge, then since $R$ is not separating, $K-V(R)$ is connected, so there is a path joining the two end rungs of $H_R$ through $K-V(R)$, the ports of $R$, and the edges of $R$ outside $H_R$, using no edge in $E(H_R)$; this path corresponds to a walk in $K'$ joining the two endpoints of $e$ not using $e$, so $e$ lies on a cycle of $K'$.
Hence $K'$ is bridgeless.
Finally, since $K$ is connected, any two vertices of $K'$ are joined by a path in $K$, which corresponds to a walk in $K'$ joining them.
Hence $K'$ is connected.
\end{proof}

\subsection{Decompressing an Edge}\label{appcopy:sec:headcovers}
Let $R\in\cC$.
The compressed edge $e_R$ has no parallel edge in $K'$, and its ports as an induced subgraph of $K'$ are the four ports of $H_R$ in $K$ (Appendix~\ref{appcopy:sec:compression}), so $H_R$ and $e_R$ have the same states.
For each state $S$, there is exactly one join $J'_S$ of $e_R$ with state $S$: it consists of $e_R$ if $S$ has exactly one port at $y_R$, and is empty otherwise.
A $T_S$-join of $H_R$ has the \emph{compressed pairing} if its open paths pair the ports of $S$ in the same way as the open paths of $J'_S$; this is a restriction only when $|S|=4$, where the two ports at $y_R$ must be paired with each other, and the two ports at $z_R$ with each other.
Since $e_R$ is a single edge of mass $0$, the join $J'_S$ contains no cycle and $\mu(e_R\setminus J'_S)=0$; hence $\exc_{e_R,S}(J'_S)=\varepsilon_S(J'_S)=i_S(J'_S)$, which is $2$ if $S=\emp$, $1$ if $S$ consists of the two ports at one of $y_R,z_R$, and $0$ otherwise.

\begin{lemma}\label{appcopy:lem:squarecover}
Let $R=abcd$ be a compressible square, labeled as in Appendix~\ref{appcopy:sec:compression}, with opposite pair sums $\lambda<\Lambda$.
For every state $S$ of its head $H_R$, there is a $T_S$-join $J_S$ of $H_R$ that has the compressed pairing and satisfies
\[
\exc_{H_R,S}(J_S)\le\exc_{e_R,S}(J'_S)+1+\lambda.
\]
\end{lemma}

\begin{proof}
Here $T_S$ is the set of corners of the square whose ports are in $S$.
A $T_S$-join exists, and any two differ by a set of edges of the square in which every degree is even, that is, by $\emp$ or the whole square; so there are exactly two $T_S$-joins of $R$, and each edge of $R$ lies in exactly one of them.
Let $J_S$ be the one that contains the heavy edge $ab$.
Then $\mu(R\setminus J_S)\le \mu_{bc}+\mu_{cd}+\mu_{da}=\mu_{bc}+\mu_{da}=\lambda$.

We claim that $J_S$ has the compressed pairing and satisfies $\varepsilon_S(J_S)\leq \varepsilon_S(J'_S)+1$.
Indeed, if $S=\emp$, then $J_S$ is the square cycle and $\varepsilon_S(J'_S)=2$, so $\varepsilon_S(J_S)=2=\varepsilon_S(J'_S)$.
If $|S|=4$, then $J_S=\{ab,cd\}$, which has the compressed pairing, so $\varepsilon_S(J_S)=0\le \varepsilon_S(J'_S)$.
If $|S|=2$, then $J_S$ consists of one path and possibly isolated vertices; the pairing of the two ports is automatic.
If $S$ consists of the ports at $a,b$, then $J_S=\{ab\}$ and $\varepsilon_S(J'_S)=1$, so $\varepsilon_S(J_S)=2=\varepsilon_S(J'_S)+1$.
For every other two-port state $S$, the path in $J_S$ contains at least three vertices, so $\varepsilon_S(J_S)\le1\le \varepsilon_S(J'_S)+1$.
This proves the claim.

Hence, for every state $S$, we have $\exc_{H_R,S}(J_S)\le \varepsilon_S(J_S)+\lambda\le \varepsilon_S(J'_S)+1+\lambda=\exc_{e_R,S}(J'_S)+1+\lambda$.
\end{proof}

\begin{figure}[ht]
\centering
\begin{tikzpicture}[scale=0.8,
  vx/.style={circle,fill=black,inner sep=1.3pt}]
\node[vx,label=above:{$a$}] (a) at (0,1.2) {};
\node[vx,label=below:{$b$}] (b) at (0,0) {};
\node[vx,label=above:{$c$}] (c) at (1.6,1.2) {};
\node[vx,label=below:{$d$}] (d) at (1.6,0) {};
\node[vx,label=above:{$e$}] (e) at (3.2,1.2) {};
\node[vx,label=below:{$f$}] (f) at (3.2,0) {};
\draw (a)--(b) (c)--(d) (e)--(f);
\draw (a)--(c)--(e) (b)--(d)--(f);
\draw[gray,dashed] (a)--++(-0.8,0) (b)--++(-0.8,0)
                   (e)--++(0.8,0) (f)--++(0.8,0);
\node[left] at (-0.8,0.6) {\small ports at $y_R$};
\node[right] at (4.0,0.6) {\small ports at $z_R$};
\end{tikzpicture}
\caption{The head of a compressible ladder, labeled as in Lemma~\ref{appcopy:lem:twocovers}: rungs $ab,cd,ef$, rails $ac,ce,bd,df$, and ports (dashed) at $a,b$ and at $e,f$, which become the ports of the compressed edge at $y_R$ and at $z_R$.}
\label{appcopy:fig:head}
\end{figure}
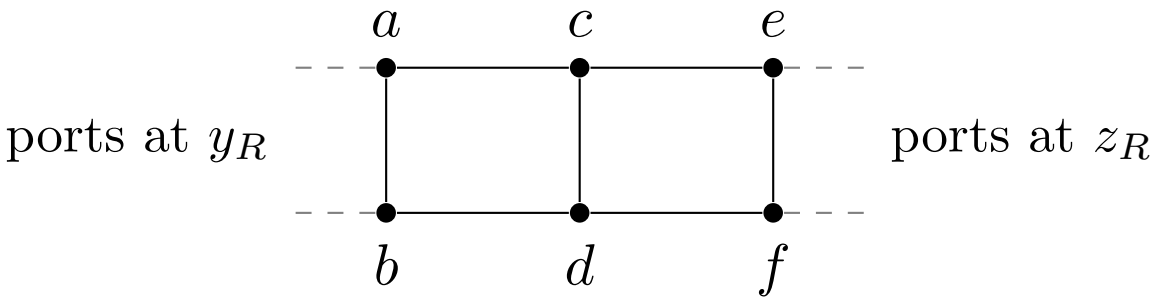

For the head of a compressible ladder, label its columns $(a,b)$, $(c,d)$, $(e,f)$, with $a,c,e$ in the top row.
Its rungs are $ab,cd,ef$, its rails $ac,ce,bd,df$, and its ports sit at $a,b,e,f$ (Figure~\ref{appcopy:fig:head}).

\begin{lemma}\label{appcopy:lem:twocovers}
Let $R$ be a compressible ladder with minimum rung mass $m$ and $H_R$ its head. Then for every state $S$ of $H_R$, there is a $T_S$-join $J_S$ of $H_R$ that has the compressed pairing and satisfies
\[
 \exc_{H_R,S}(J_S)\le\exc_{e_R,S}(J'_S)+1+\frac{\mu(H_R)-m}2 .
\]
\end{lemma}

\begin{proof}
We give two $T_S$-joins $J_0,J_1$ of $H_R$, both with the compressed pairing, such that
\begin{equation}\label{appcopy:eq:twocovers}
 \exc_{H_R,S}(J_0)+\exc_{H_R,S}(J_1)\le2\exc_{e_R,S}(J'_S)+2+\mu(H_R)-m;
\end{equation}
then it suffices to take $J_S$ to be one of $J_0,J_1$ with smaller local excess.
The following table lists $J_0,J_1$ for five states $S$, which are drawn in Figure~\ref{appcopy:fig:twocovers}; paths and cycles are given by their vertices in order, and all unlisted vertices are isolated.
The other three states $\{e,f\}, \{b,f\}, \{b,e\}$ are obtained by symmetry from $\{a,b\},\{a,e\},\{a,f\}$ respectively.
\[
\begin{array}{llll}
\toprule
\text{ports in }S & J_0 & J_1 & \varepsilon_S(J_0)+\varepsilon_S(J_1)\\
\midrule
\text{none} & \text{cycle } acdba & \text{cycle } abdfeca & 4+2=6\\
a,b,e,f & \text{paths } acdb,\ ef & \text{paths } ab,\ ecdf & 0+0=0\\
a,b & \text{path } acefdb & \text{path } ab,\ \text{cycle } cdfec & 0+2=2\\
a,e & \text{path } acdfe & \text{path } abdce & 1+1=2\\
a,f & \text{path } abdcef & \text{path } acdf & 0+2=2\\
\bottomrule
\end{array}
\]
When $S$ consists of all four ports, both joins pair $a$ with $b$ and $e$ with $f$, so we always have the compressed pairing.
For each state, $J_0\cup J_1$ contains all seven edges of $H_R$, and $J_0\cap J_1$ contains at least one rung which has mass at least $m$, so the omitted masses sum to $\mu(H_R\setminus J_0)+\mu(H_R\setminus J_1)\le \mu(H_R)-m$.
Since $\varepsilon_S(J'_S)=\exc_{e_R,S}(J'_S)$ is $2$ if $S=\emp$, $1$ if $S$ consists of the two ports at one of $y_R,z_R$ (that is, at $a,b$ or at $e,f$), and $0$ otherwise, the values $2\varepsilon_S(J'_S)+2$ of the five states $S$ in the table are $6,2,4,2,2$, respectively.
In all cases, we have $\varepsilon_S(J_0)+\varepsilon_S(J_1)\le2\varepsilon_S(J'_S)+2$.
Adding this to the bound on omitted mass gives~\eqref{appcopy:eq:twocovers}.
\end{proof}

\subsection{Lifting from a Compressed Kernel}\label{appcopy:sec:lifting}

\begin{restated}{lem:lift-overview}
  Let $K$ be a kernel and let $K'$ be its compressed kernel. Then $K'$ is a kernel. Moreover, if $F'$ is an even subgraph of $K'$, then there is an even subgraph $F$ of $K$ with
  \[
 \big(\tfrac k4+\tfrac s2\big)-\exc(F)\ \ge\ \big(\tfrac{k'}4+\tfrac{s'}2\big)-\exc(F')
 +g(K) .
\]
Given $F'$, such an $F$ can be found in polynomial time.
\end{restated}

\begin{figure}[t]
\centering
\begin{subfigure}{0.19\textwidth}
\centering
\begin{tikzpicture}[scale=0.58]
\LadBase{0}{2.4}{2}\LadPorts{0}{2.4}{2}{poff}{poff}{poff}{poff}
\LT{0}{2.4}{0}\LR{0}{2.4}{1}\LB{0}{2.4}{0}\LR{0}{2.4}{0}
\LadDots{0}{2.4}{2}
\node[iso] at (2,3.4) {};
\node[iso] at (2,2.4) {};
\LadBase{0}{0}{2}\LadPorts{0}{0}{2}{poff}{poff}{poff}{poff}
\LR{0}{0}{0}\LB{0}{0}{0}\LB{0}{0}{1}\LR{0}{0}{2}\LT{0}{0}{1}\LT{0}{0}{0}
\LadDots{0}{0}{2}
\end{tikzpicture}
\caption{$\emp$}
\end{subfigure}\hfill
\begin{subfigure}{0.19\textwidth}
\centering
\begin{tikzpicture}[scale=0.58]
\LadBase{0}{2.4}{2}\LadPorts{0}{2.4}{2}{pon}{pon}{pon}{pon}
\LT{0}{2.4}{0}\LR{0}{2.4}{1}\LB{0}{2.4}{0}\LR{0}{2.4}{2}
\LadDots{0}{2.4}{2}
\LadBase{0}{0}{2}\LadPorts{0}{0}{2}{pon}{pon}{pon}{pon}
\LR{0}{0}{0}\LT{0}{0}{1}\LR{0}{0}{1}\LB{0}{0}{1}
\LadDots{0}{0}{2}
\end{tikzpicture}
\caption{$a,b,e,f$}
\end{subfigure}\hfill
\begin{subfigure}{0.19\textwidth}
\centering
\begin{tikzpicture}[scale=0.58]
\LadBase{0}{2.4}{2}\LadPorts{0}{2.4}{2}{pon}{pon}{poff}{poff}
\LT{0}{2.4}{0}\LT{0}{2.4}{1}\LR{0}{2.4}{2}\LB{0}{2.4}{1}\LB{0}{2.4}{0}
\LadDots{0}{2.4}{2}
\LadBase{0}{0}{2}\LadPorts{0}{0}{2}{pon}{pon}{poff}{poff}
\LR{0}{0}{0}\LR{0}{0}{1}\LB{0}{0}{1}\LR{0}{0}{2}\LT{0}{0}{1}
\LadDots{0}{0}{2}
\end{tikzpicture}
\caption{$a,b$}
\end{subfigure}\hfill
\begin{subfigure}{0.19\textwidth}
\centering
\begin{tikzpicture}[scale=0.58]
\LadBase{0}{2.4}{2}\LadPorts{0}{2.4}{2}{pon}{poff}{pon}{poff}
\LT{0}{2.4}{0}\LR{0}{2.4}{1}\LB{0}{2.4}{1}\LR{0}{2.4}{2}
\LadDots{0}{2.4}{2}
\node[iso] at (0,2.4) {};
\LadBase{0}{0}{2}\LadPorts{0}{0}{2}{pon}{poff}{pon}{poff}
\LR{0}{0}{0}\LB{0}{0}{0}\LR{0}{0}{1}\LT{0}{0}{1}
\LadDots{0}{0}{2}
\node[iso] at (2,0) {};
\end{tikzpicture}
\caption{$a,e$}
\end{subfigure}\hfill
\begin{subfigure}{0.19\textwidth}
\centering
\begin{tikzpicture}[scale=0.58]
\LadBase{0}{2.4}{2}\LadPorts{0}{2.4}{2}{pon}{poff}{poff}{pon}
\LR{0}{2.4}{0}\LB{0}{2.4}{0}\LR{0}{2.4}{1}\LT{0}{2.4}{1}\LR{0}{2.4}{2}
\LadDots{0}{2.4}{2}
\LadBase{0}{0}{2}\LadPorts{0}{0}{2}{pon}{poff}{poff}{pon}
\LT{0}{0}{0}\LR{0}{0}{1}\LB{0}{0}{1}
\LadDots{0}{0}{2}
\node[iso] at (0,0) {};
\node[iso] at (2,1) {};
\end{tikzpicture}
\caption{$a,f$}
\end{subfigure}
\caption{The $T_S$-joins $J_0$ (top) and $J_1$ (bottom) in the proof of Lemma~\ref{appcopy:lem:twocovers} for five states of the head, labeled as in Figure~\ref{appcopy:fig:head}; each subfigure is labeled by the ports in $S$.
Thick edges and port half-edges are used; circled vertices are isolated.}
\label{appcopy:fig:twocovers}
\end{figure}

\begin{proof}
By Lemma~\ref{appcopy:lem:valid}, $K'$ is a kernel.
For each $R\in\cC$, let $S_R$ be the set of ports of $H_R$ in $F'$, and let $J_R$ be a $T_{S_R}$-join of $H_R$ with the compressed pairing: the join $J_{S_R}$ of Lemma~\ref{appcopy:lem:squarecover} if $R$ is a square, and that of Lemma~\ref{appcopy:lem:twocovers} if $R$ is a ladder.
Put
\[
 F=\Bigl(F'\setminus\{e_R:R\in\cC\}\Bigr)\cup\bigcup_{R\in\cC}J_R .
\]
Then $F$ is an even subgraph of $K$, computed in polynomial time: it agrees with $F'$ outside the heads and compressed edges, and on each head $H_R$ its restriction is a $T_{S_R}$-join with the state $S_R$ that $F'$ has at $e_R$.

Since each $J_R$ has the compressed pairing, replacing $F'\cap\{e_R\}=J'_{S_R}$ (Appendix~\ref{appcopy:sec:headcovers}) by $J_R$ for every $R$ reroutes each cycle of $F'$ through the heads and adds the cycles of the $J_R$; isolated vertices and omitted masses change only inside the heads and on the compressed edges.
Hence
\[
 \exc(F)-\exc(F')=\sum_{R\in\cC}\bigl(\exc_{H_R,S_R}(J_R)-\exc_{e_R,S_R}(J'_{S_R})\bigr).
\]
We bound each term on the right hand side by showing that for each $R\in\cC$,
\begin{equation}\label{appcopy:eq:lift-one}
 \exc_{H_R,S_R}(J_R)-\exc_{e_R,S_R}(J'_{S_R})\le\frac{|H_R|-2}4+\frac{\mu(H_R)}2-g_R .
\end{equation}
Indeed, if $R$ is a compressible square, then $|H_R|=4$, $\mu(H_R)=\Lambda+\lambda$, and $g_R=\frac12$, so the right side of~\eqref{appcopy:eq:lift-one} is $\frac12(\Lambda+\lambda)$.
By Lemma~\ref{appcopy:lem:squarecover}, the left side is at most $1+\lambda$, and $1+\lambda\le\frac12(\Lambda+\lambda)$ since $R$ is unbalanced and $\Lambda\ge\lambda+2$.
If $R$ is a compressible ladder, then $|H_R|=6$ and $g_R=\frac m2$, so the right side of~\eqref{appcopy:eq:lift-one} is $1+\frac12(\mu(H_R)-m)$, which bounds the left side by Lemma~\ref{appcopy:lem:twocovers}.

Since $k-k'=\sum_{R\in\cC}(|H_R|-2)$ and $s-s'=\sum_{R\in\cC}\mu(H_R)$, summing~\eqref{appcopy:eq:lift-one} over $R\in\cC$ gives
\[
 \exc(F)-\exc(F')\le\frac{k-k'}4+\frac{s-s'}2-\sum_{R\in\cC}g_R ,
\]
which rearranges to the claimed inequality.
\end{proof}

\section{Proof of Lemma~\ref{thm:S-overview}}\label{app:induction}

We use even subgraphs and excess also in subcubic graphs $G$ with vertices of degree two.
The \emph{excess} of an even subgraph $F$ of $G$ is the number of vertices incident to no edge of $F$, plus twice the number of cycles of $F$, plus the mass of the edges not in $F$.

A \emph{pseudo-kernel} is a graph $Q$ with nonnegative integer edge masses, each of whose components is either a loopless bridgeless cubic (multi-)graph, or a cycle with at least two vertices (a \emph{cycle component}).
In particular, every kernel is a pseudo-kernel.
For a pseudo-kernel $Q$, let $k_Q$ be the number of its degree-three vertices and $s_Q$ its total edge mass.
We define its \emph{budget} as $\beta_Q=\frac{k_Q}4+\frac{s_Q}2$.
In a pseudo-kernel, \emph{suppressing} a vertex of degree two means replacing its two incident edges by one edge whose mass is the sum of their masses; note that we do not add mass for the suppressed vertex.

\subsection{Removing a Square}\label{app:square-removal}
Let $R=abcd$ be an unbalanced square of a pseudo-kernel $Q$ whose heavy edges both have positive mass, such that $R$ is not a cycle component. We label $R$ in cyclic order so that its heavy edges are $ab,cd$, as in Figure~\ref{fig:operations-overview}.
To \emph{remove} $R$, first define a graph $Q''$ with edge masses $\mu''$ as follows (see Figure~\ref{fig:operations-overview}).
\begin{enumerate}[label=\textup{(R\arabic*)}]
\item\label{op:R1}
  If there is a $3$-edge cut $\delta(Y)$ of $Q$ containing the two light edges $ad,bc$, then choose such an edge cut $\delta(Y)$ and let $f$ be the edge in $\delta(Y)\setminus\{ad,bc\}$.
  Then $Q''=Q\setminus\{ab,cd\}$ with $\mu''_{ad}=\mu_{bc}$, $\mu''_{bc}=\mu_{ad}$, $\mu''_f=\mu_f+\mu_{ab}+\mu_{cd}=\mu_f+\Lambda$, and $\mu''(e)=\mu(e)$ for all other edges $e$ of $Q''$.
\item\label{op:R2} Otherwise, let $Q''=Q\setminus\{ad,bc\}$ with $\mu''_{ab}=\min\{\mu_{cd},\Lambda-\lambda-1\}$, $\mu''_{cd}=\Lambda-\lambda-\mu''_{ab}$, and $\mu''_e=\mu_e$ for all other edges $e$ of $Q''$.

Note that, since $\mu_{ab},\mu_{cd}\ge1$ and $\Lambda\ge\lambda+2$, we have
\begin{equation}\label{eq:R2-masses}
 1\le \mu''_{ab}\le \mu_{cd},\qquad 1\le \mu''_{cd}\le \mu_{ab},\qquad \mu''_{ab}+\mu''_{cd}=\Lambda-\lambda .
\end{equation}
\end{enumerate}
Let $Q'$ be the graph obtained from $Q''$ by suppressing all degree-two vertices that do not lie on a cycle component.
We call $Q'$ the graph obtained from $Q$ by removing $R$.

The four vertices of $R$ no longer have degree three in $Q'$, and suppression does not change the total mass.
In~\ref{op:R1} the total mass is unchanged, since the mass $\Lambda=\mu_{ab}+\mu_{cd}$ of the deleted edges moves to $f$, and the masses of $ad, bc$ are swapped.
In~\ref{op:R2} the masses $\mu$ of the four edges of $R$, which sum to $\Lambda+\lambda$, are replaced by two edge masses $\mu''_{ab}+\mu''_{cd}=\Lambda-\lambda$.
Hence
\begin{equation}\label{eq:budget-drop}
 \beta_Q-\beta_{Q'}=\begin{cases}
  1 & \text{if~\ref{op:R1} is applied},\\
  1+\lambda & \text{if~\ref{op:R2} is applied}.
 \end{cases}
\end{equation}
Moreover, if~\ref{op:R2} is applied, then the edges $ab, cd$ of $Q''$ have positive mass, by~\eqref{eq:R2-masses}.

We now bound the excess of an even subgraph of $Q$ lifted from an even subgraph of $Q'$.

\begin{lemma}\label{lem:square-lift}
Let $Q$ be a pseudo-kernel, $R=abcd$ an unbalanced square of $Q$ whose heavy edges both have positive mass, such that $R$ is not a cycle component, and $Q'$ the graph obtained by removing $R$.
Every even subgraph $F'$ of $Q'$ lifts in polynomial time to an even subgraph $F$ of $Q$, as follows.
\begin{itemize}
\item[(i)] \emph{If \ref{op:R1} is applied:} $\exc(F)\le\exc(F')$.
\item[(ii)] \emph{If \ref{op:R2} is applied:} $\exc(F)\le\exc(F')+\lambda$.
\end{itemize}
\end{lemma}

\begin{proof}
Let $F'$ be an even subgraph of $Q'$.
To obtain an even subgraph of $Q$, first let $F''$ be the even subgraph of $Q$ obtained by taking the edges of $F'$, expanding each edge into the path it represents in $Q$ if it is a new edge.
Note that $F''$ uses at most two edges of $R$, and if it uses two, then it is a perfect matching.

Define $F$ as follows.
If $F''$ uses two edges of $R$, put $F=F''$.
Otherwise, put $F=F''\triangle E(R)$ (that is, if $F''$ uses exactly one edge of $R$, then replace that edge by the three-edge path in $R$ with the same endpoints, and if $F''$ uses no edges of $R$, then add the square).
We say that $F$ is obtained from $F'$ by \emph{filling} the square $R$ (Figure~\ref{fig:filling}).
It is easy to see that $F$ is an even subgraph of $Q$ and that we can obtain $F$ from $F'$ in polynomial time.
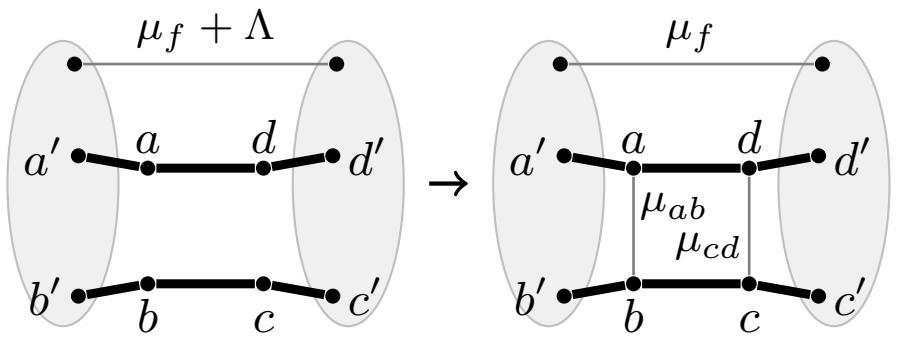
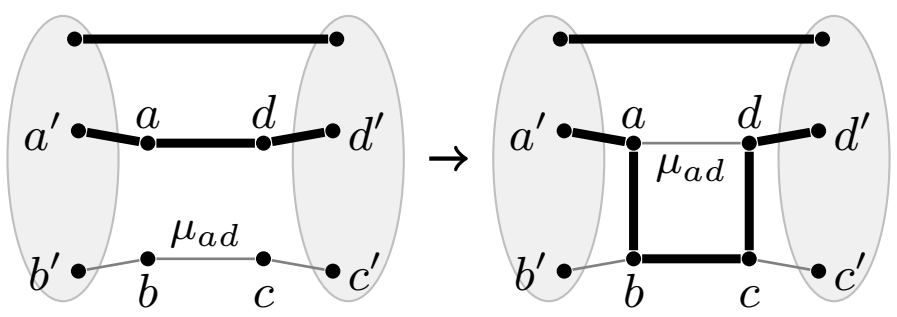
\begin{figure}[t]
\centering
\tikzset{
  fl/.style={scale=0.51},
  gone/.style={draw=none},
  un/.style={gray,line width=0.5pt},
  side/.style={draw=gray!50,fill=gray!12}}
\newcommand{\FlVerts}{%
  \node[vx,label={[inner sep=1pt]above:{\footnotesize$a$}}] (a) at (0,1.5) {};
  \node[vx,label={[inner sep=1pt]below:{\footnotesize$b$}}] (b) at (0,0) {};
  \node[vx,label={[inner sep=1pt]below:{\footnotesize$\vphantom{b}c$}}] (c) at (1.5,0) {};
  \node[vx,label={[inner sep=1pt]above:{\footnotesize$d$}}] (d) at (1.5,1.5) {};}
\newcommand{\FlEdges}[8]{%
  \draw[#1] (a)--(b); \draw[#2] (b)--(c); \draw[#3] (c)--(d); \draw[#4] (d)--(a);
  \draw[#5] (a)--(a1); \draw[#6] (b)--(b1); \draw[#7] (c)--(c1); \draw[#8] (d)--(d1);}
\newcommand{\FlCut}[9]{%
  \draw[side] (-1.10,0.95) ellipse (0.72 and 1.85);
  \draw[side] (2.60,0.95) ellipse (0.72 and 1.85);
  \node[vx] (f1) at (-0.95,2.5) {}; \node[vx] (f2) at (2.45,2.5) {};
  \draw[#9] (f1)--(f2);
  \begin{scope}[yshift=-0.35cm]
  \FlVerts
  \node[vx,label={[inner sep=1pt]left:{\footnotesize$a'$}}] (a1) at (-0.9,1.66) {};
  \node[vx,label={[inner sep=1pt]left:{\footnotesize$b'$}}] (b1) at (-0.9,-0.16) {};
  \node[vx,label={[inner sep=1pt]right:{\footnotesize$c'$}}] (c1) at (2.4,-0.16) {};
  \node[vx,label={[inner sep=1pt]right:{\footnotesize$d'$}}] (d1) at (2.4,1.66) {};
  \end{scope}
  \FlEdges{#1}{#2}{#3}{#4}{#5}{#6}{#7}{#8}}
\begin{subfigure}{0.49\textwidth}
\centering
\begin{tikzpicture}[fl]
\path (0,-1.3) (0,3.1);
\begin{scope}[yshift=-0.2cm]
\FlCut{gone}{on}{gone}{on}{on}{on}{on}{on}{un}
\path (f1)--(f2) node[midway,above,inner sep=2pt]{\scriptsize$\mu_f+\Lambda$};
\draw[->,thick] (3.65,0.95)--(4.15,0.95);
\begin{scope}[xshift=6.3cm]
\FlCut{un}{on}{un}{on}{on}{on}{on}{on}{un}
\path (a)--(b) node[pos=0.3,right,inner sep=1pt]{\scriptsize$\mu_{ab}$};
\path (c)--(d) node[pos=0.3,left,inner sep=1pt]{\scriptsize$\mu_{cd}$};
\path (f1)--(f2) node[midway,above,inner sep=2pt]{\scriptsize$\mu_f$};
\end{scope}
\end{scope}
\end{tikzpicture}
\caption{\ref{op:R1}, $F''\cap E(R)=\{ad,bc\}$}\label{fig:filling-bcda}
\end{subfigure}%
\begin{subfigure}{0.49\textwidth}
\centering
\begin{tikzpicture}[fl]
\path (0,-1.3) (0,3.1);
\begin{scope}[yshift=-0.2cm]
\FlCut{gone}{un}{gone}{on}{on}{un}{un}{on}{on}
\path (b)--(c) node[midway,above,inner sep=2pt]{\scriptsize$\mu_{ad}$};
\draw[->,thick] (3.65,0.95)--(4.15,0.95);
\begin{scope}[xshift=6.3cm]
\FlCut{on}{on}{on}{un}{on}{un}{un}{on}{on}
\path (d)--(a) node[midway,below,inner sep=2pt]{\scriptsize$\mu_{ad}$};
\end{scope}
\end{scope}
\end{tikzpicture}
\caption{\ref{op:R1}, $F''\cap\delta(Y)=\{f,ad\}$}\label{fig:filling-fda}
\end{subfigure}
\caption{Filling the square $R$ in two cases.
In each panel, the left drawing shows $F''$ in $Q''$ and the right drawing shows the filled even subgraph $F$ in $Q$.
Thick edges are used; unused edges whose masses change between the two drawings are labeled with their masses, $\mu''$ on the left and $\mu$ on the right.}
\label{fig:filling}
\end{figure}

Note that $i(F)\le i(F')$ and $c(F)=c(F')+\gamma$, where $\gamma=1$ if $F''\cap E(R)=\emp$ and $\gamma=0$ otherwise.
Hence,
\begin{equation}\label{eq:filling}
 \exc(F)\le\exc(F')+2\gamma-\mu''(Q''\setminus F'')+\mu(Q\setminus F),
\end{equation}
Note that $F$ and $F''$ agree on all edges outside of $R$, and $\mu''_e=\mu_e$ for every edge $e$ of $Q''$ outside $R$ except possibly $f$ when~\ref{op:R1} is applied.

\paragraph{Case \ref{op:R1}.} Here $\delta(Y)=\{f,ad,bc\}$, the heavy edges $ab,cd$ are deleted, and $\mu''_{ad}=\mu_{bc}, \mu''_{bc}=\mu_{ad}$, and $\mu''_f=\mu_f+\Lambda$.
Since $|F''\cap \delta(Y)|$ is even, it is equal to either 0 or 2.

Suppose $F''\cap\delta(Y)=\{ad,bc\}$ (see Figure~\ref{fig:filling-bcda}). Then $\gamma=0$, $F''$ omits $f$, and $F$ omits $f, ab, cd$, so
\[\mu(Q\setminus F)-\mu''(Q''\setminus F'')=\mu_f+\mu_{ab}+\mu_{cd}-\mu''_f= \Lambda-\Lambda=0.\]
Hence, by~\eqref{eq:filling}, $\exc(F)\le\exc(F')$.

Suppose $f\in F''\cap\delta(Y)$ (see Figure~\ref{fig:filling-fda}). Then $\gamma=0$ and $F''$ omits exactly one of $ad, bc$.
Let $e''\in\{ad,bc\}\setminus F''$ be the edge omitted by $F''$.
Since $F=F''\triangle R$, $F$ only omits the edge $e\in\{ad, bc\}\setminus\{e''\}$ in $R$, and since $\mu''_{ad}=\mu_{bc}$ and $\mu''_{bc}=\mu_{ad}$, we have
\[\mu(Q\setminus F)-\mu''(Q''\setminus F'')=\mu_{e}-\mu''_{e''}= \mu_{e}-\mu_{e}=0.\]
Hence, by~\eqref{eq:filling}, $\exc(F)\le\exc(F')$.

Suppose $F''\cap\delta(Y)=\emp$. Then $\gamma=1$, $F''$ omits the three edges $f, ad, bc$, and $F$ uses all edges of $R$ and omits $f$, so
  \[\mu(Q\setminus F)-\mu''(Q''\setminus F'')=\mu_f-(\mu''_f+\mu''_{ad}+\mu''_{bc})= -\Lambda-\lambda\le -2,\]
since $\Lambda\ge\lambda+2$ and $\lambda\ge 0$.
Hence, by~\eqref{eq:filling}, $\exc(F)\le\exc(F')+2-\Lambda-\lambda\le \exc(F')$.

\paragraph{Case \ref{op:R2}.}
Here the light edges $ad,bc$ are deleted, and $\mu''_{ab}=\min\{\mu_{cd},\Lambda-\lambda-1\}$ and $\mu''_{cd}=\Lambda-\lambda-\mu''_{ab}$.

Suppose $F''\cap\{ab,cd\}=\{ab,cd\}$. Then $\gamma=0$, $F''$ does not omit any edge of $E(R)\cap E(Q'')$, and $F$ omits $ad, bc$, so
\[\mu(Q\setminus F)-\mu''(Q''\setminus F'')=\mu_{ad}+\mu_{bc} -0=\lambda.\]
Hence, by~\eqref{eq:filling}, $\exc(F)\le\exc(F')+\lambda$.

Suppose $F''\cap\{ab,cd\}=\emp$. Then $\gamma=1$, $F''$ omits the two edges $ab,cd$, and $F$ does not omit any edge of $R$, so
\[\mu(Q\setminus F)-\mu''(Q''\setminus F'')=0-(\mu''_{ab}+\mu''_{cd})=-(\Lambda-\lambda)\le -2,\]
by~\eqref{eq:R2-masses} and since $\Lambda\ge\lambda+2$.
Hence, by~\eqref{eq:filling}, $\exc(F)\le\exc(F')$.

Suppose $|F''\cap \{ab,cd\}|=1$. Then $\gamma=0$. Let $e''\in\{ab,cd\}\setminus F''$ be the edge omitted by $F''$, and let $e$ be the other edge in $\{ab,cd\}$.
Then $\mu_e+\mu_{e''}=\Lambda$ and, by~\eqref{eq:R2-masses}, $\mu''_e\le\mu_{e''}$ and $\mu''_e+\mu''_{e''}= \Lambda-\lambda$.
Since $F=F''\triangle E(R)$, $F$ only omits $e$, so
\[\mu(Q\setminus F)-\mu''(Q''\setminus F'')=\mu_e-\mu''_{e''}
=\mu_e-(\Lambda-\lambda-\mu''_e)
\le \mu_e+\mu_{e''}-\Lambda+\lambda \le\lambda.\]
Hence, by~\eqref{eq:filling}, $\exc(F)\le \exc(F')+\lambda$.
\end{proof}

Next, we verify that the graph $Q'$ obtained from a pseudo-kernel $Q$ by removing $R$ is again a pseudo-kernel.
\begin{lemma}\label{lem:square-removal}
Let $Q$ be a pseudo-kernel and $R=abcd$ an unbalanced square of $Q$ whose heavy edges both have positive mass, such that $R$ is not a cycle component.
The graph $Q'$ obtained by removing $R$ is a pseudo-kernel.
If~\ref{op:R1} is applied, then $Q'$ has as many components as $Q$, and if~\ref{op:R2} is applied, then $Q'$ has at most one component more than $Q$.
\end{lemma}

\begin{proof}
Let $C$ be the component of $Q$ containing $R$.
Since $R$ is not a cycle component, $C$ is a loopless bridgeless cubic graph.
Recall that $Q'$ is obtained from $Q''$ by suppression, and $Q''$ is obtained from $Q$ by deleting an opposite pair of edges of $R$.

We show that $Q''$ is bridgeless.
Note that every component $D$ of $C-E(R)$ contains at least two vertices of $R$.
Indeed, we have $\delta_C(D)\subseteq E(R)$, and since $C$ is connected, $D$ has at least one vertex of $R$.
If $D$ has exactly one vertex of $R$, say $x\in V(R)$, then the third edge on $x$ not in $E(R)$ would be a bridge in $C$, a contradiction.
Also note that every bridge of $C-E(R)$ separates vertices of $R$; otherwise it would also be a bridge of $C$.

Suppose \ref{op:R1} is applied with $3$-edge cut $\delta_C(Y)=\{f,ad,bc\}$, so $Q''=Q-\{ab,cd\}$.
Assume without loss of generality that $a,b\in Y$ and $c,d\notin Y$.
We first show that $C-E(R)$ is connected.
Suppose not.
Then $C-E(R)$ has two components, each containing two vertices of $R$.
The component of $C-E(R)$ not containing $f$ has no edge of $\delta(Y)$ (since the other two edges of $\delta(Y)$ are in $E(R)$), so its two vertices of $R$ are either both in $Y$ or both not in $Y$.
Hence, the other component of $C-E(R)$, which contains $f$, also has its two vertices of $R$ on one side of $\delta(Y)$.
But $f\in\delta(Y)$ is a bridge of that component, so $f$ does not separate two vertices of $R$, a contradiction.

So $C-E(R)$ is connected and $f$ is a bridge of $C-E(R)$ separating $\{a,b\}$ from $\{c,d\}$.
Hence, in $Q''$, both $ad, bc$ lie on a cycle.
So if $Q''$ has a bridge $e$, then neither $ad$ nor $bc$ joins the two sides of $e$, so $e$ separates $\{a,d\}$ from $\{b,c\}$.
But since $e$ is not equal to $ad$ nor $bc$, $e$ is also a bridge in $C-E(R)$.
This implies that $e,f$ are two bridges of $C-E(R)$ that give crossing cuts, which is impossible.

Now suppose \ref{op:R2} is applied, so $Q''=Q-\{ad,bc\}$.
If $C-E(R)$ is connected, then the edges $ab, cd$ each lie on a cycle in $Q''$.
So if $Q''$ has a bridge $e$, then it separates $\{a,b\}$ from $\{c,d\}$, and would form a $3$-edge cut together with $ad,bc$, a contradiction since in this case we would have applied \ref{op:R1}.

If $C-E(R)$ has two components, then each component contains two vertices of $R$, and every bridge of $C-E(R)$ separates the two vertices of $R$ in one of those components.
If one component contains $a,b$ and the other contains $c,d$, then each edge $ab, cd$ closes a path containing every bridge of its component into a cycle.
Otherwise, each of the edges $ab, cd$ joins the two components, and the edges $ab, cd$ and paths through both components form a cycle containing every bridge of $C-E(R)$.
This proves the claim that $Q''$ is bridgeless in all cases.

Suppressing degree-two vertices preserves bridgelessness.
Since every degree-two vertex that is not on a cycle component is suppressed, every component that is not a cycle is cubic and bridgeless, and hence loopless.
Cycle components are not suppressed and have at least two vertices, since deleting edges creates no loops.
Therefore $Q'$ is a pseudo-kernel.

Since $C$ is connected and bridgeless and $Q''$ is obtained from $Q$ by deleting two edges, $Q''$ (and hence $Q'$) has at most one more component than $Q$.
If \ref{op:R1} was applied, then $C-E(R)$ is connected, so $Q'$ has the same number of components as $Q$.
\end{proof}

\subsection{Refining Theorem \ref{thm:WYY-overview}}\label{app:budget}

We use the algorithm of Wigal, Yoo, and Yu~\cite{WYY} for even subgraphs containing a root edge; the statements we cite are those of the corrected version of~\cite{WYY}.
A \emph{rooted graph} $(H,e)$ consists of an unweighted connected bridgeless subcubic graph $H$ and a designated edge $e=uv$ of $H$, called the \emph{root}, such that $H-e$ is simple.
Write $n(H)$ and $n_2(H)$ for the number of vertices and vertices of degree two, respectively, and put $\beta(H)=(n(H)+n_2(H))/4$; if $H$ is the expansion of a kernel $K$, then $\beta(H)=\beta_K$.

\begin{lemma}[{\cite{WYY}}]\label{lem:wyy-completion}
For every rooted graph $(H,e)$ with $e=uv$, we can construct in polynomial time an even subgraph $F$ of $H$ with $e\in F$ and
\[
 \exc(F)\le\begin{cases}
  \beta(H)+1 & \text{if $H-\{u,v\}$ is nonempty and connected},\\[2pt]
  \beta(H)+\frac32 & \text{otherwise}.
 \end{cases}
\]
\end{lemma}

The existence of $F$ follows from~\cite[Theorem~2.4\,(T1)]{WYY}: an even subgraph of $H$ containing $e$ with excess at most $\beta(H)+\frac32$ always exists, and one with excess at most $\beta(H)+1$ exists unless $H$ is a loop or $(H,e)$ is a rooted $\theta$-chain, in which case $H-\{u,v\}$ is empty or disconnected.
The algorithm of~\cite[Algorithm~2]{WYY} finds such an even subgraph in polynomial time~\cite[Corollary~6.8]{WYY}.

\begin{lemma}\label{lem:closing}
Let $K$ be a kernel, and let $e$ be an edge of $K$.
In polynomial time we can construct
\begin{enumerate}[label=\textup{(\roman*)}]
\item\label{closing:one} an even subgraph of $K$ of excess at most $\beta_K+1$;
\item\label{closing:heavy} if $\mu_e\ge2$, an even subgraph of $K$ of excess at most $\beta_K+\frac12$; and
\item\label{closing:unit} if $\mu_e=1$, either an even subgraph of $K$ of excess at most $\beta_K+\frac12$ or a unit digon of $K$ that does not contain $e$.
\end{enumerate}
\end{lemma}

\begin{proof}
For~\ref{closing:one}, Theorem~\ref{thm:WYY-overview} gives an even subgraph of $K$ of excess at most $\frac k4+\frac s2+1=\beta_K+1$.

Let $H$ be the graph obtained from $K$ by expanding every edge except $e$, and take $e$ as the root of $H$.
The vertices of degree two of $H$ are its $s-\mu_e$ subdivision vertices, so $n(H)=k+s-\mu_e$, $n_2(H)=s-\mu_e$, and
\[
 \beta(H)=\frac{k+2(s-\mu_e)}4=\beta_K-\frac{\mu_e}2.
\]

We first check that $(H,e)$ is a rooted graph.
Since the kernel $K$ has no massless digon, $H-e$ is simple; the root $e$ may be parallel to an edge of mass $0$.
The graph $H$ is connected, bridgeless, and subcubic.

Let $F$ be the even subgraph of $H$ containing $e$ given by Lemma~\ref{lem:wyy-completion}.
Suppressing the subdivision vertices turns $F$ into an even subgraph $F_K$ of $K$.
The excess of $F_K$ in $K$ equals the excess of $F$ in $H$.
If $\mu_e\ge2$, then $\exc(F_K)\le \beta(H)+\frac32=\beta_K-\frac{\mu_e}2+\frac32\le \beta_K+\frac12$.
This proves~\ref{closing:heavy}.

Now suppose that $\mu_e=1$.
If some edge $e'$ of $K$ has mass at least two, then~\ref{closing:heavy}, applied to $e'$, gives an even subgraph of excess at most $\beta_K+\frac12$.
So we may assume that every edge of $K$ has mass $0$ or $1$.
If $k=2$, then the two edges of $K$ other than $e$ either form a unit digon or have masses $0$ and $1$; in the second case, the cycle formed by $e$ and the other edge of mass one has excess $2=\beta_K+\frac12$.
So we may also assume that $k\ge4$.

\emph{Case 1: $K$ has no $2$-edge cut.}
Then $K$ is $3$-edge-connected, and $K$ is simple, because the two vertices of a digon would form a shore of a $2$-edge cut.
Let $u,v$ be the endpoints of $e$.
The graph $K-\{u,v\}$ is connected: otherwise each component of $K-\{u,v\}$ would send at least three edges to $\{u,v\}$, but only four edges leave $\{u,v\}$.
Hence $H-\{u,v\}$ is connected as well, and it is nonempty since $k\ge4$.
By Lemma~\ref{lem:wyy-completion}, $\exc(F_K)\le \beta(H)+1=\beta_K+\frac12$.

\emph{Case 2: $K$ has a $2$-edge cut.}
Let $\delta(A)$ be a $2$-edge cut of $K$.
Choose an inclusion-minimal nonempty set $X_1\subseteq A$ such that $\delta(X_1)$ is a $2$-edge cut, and choose $X_2\subseteq V(K)\setminus A$ in the same way.
The sets $X_1$ and $X_2$ are disjoint.
We claim that, for each $i\in\{1,2\}$, either $K[X_i]$ is a unit digon or $K$ has an even subgraph of excess at most $\beta_K+\frac12$.
The claim proves the lemma: if $K[X_1]$ and $K[X_2]$ are both unit digons, then at least one of these two digons does not contain $e$.

To prove the claim, fix $X\in\{X_1,X_2\}$, and let $a$ and $b$ be the endpoints in $X$ of the two edges of $\delta(X)$.
The graph $K[X]$ is connected: otherwise each component of $K[X]$ would send at least two edges to $V(K)\setminus X$, since $K$ is bridgeless, but $\delta(X)$ has only two edges.
The graph $K[X]$ is also bridgeless.
Indeed, suppose that $K[X]$ has a bridge $h$, and let $X'$ and $X''$ be the vertex sets of the two components of $K[X]-h$.
Since $h$ is not a bridge of $K$, each of $X'$ and $X''$ is incident to exactly one edge of $\delta(X)$.
Then $\delta(X')$ is a $2$-edge cut of $K$ with $X'\subsetneq X$, contrary to the choice of $X$.
In particular $a\ne b$, since otherwise the only edge of $K[X]$ at $a$ would be a bridge of $K[X]$.

Let $C$ be the cubic graph obtained from $K[X]$ by adding a new edge $ab$.
Since $K[X]$ is connected and bridgeless, so is $C$.
Moreover, $C$ has no $2$-edge cut: a $2$-edge cut of $C$ containing the edge $ab$ would give a bridge of $K[X]$, and a $2$-edge cut of $C$ not containing $ab$ would be a $2$-edge cut of $K$ with a shore properly contained in $X$.
So $C$ is $3$-edge-connected.

Let $H_X$ be the graph obtained from $C$ by expanding every edge of $C$ other than $ab$, and take $ab$ as the root of $H_X$.
As for $(H,e)$ above, $H_X-ab$ is simple and $H_X$ is connected, bridgeless, and subcubic, so $(H_X,ab)$ is a rooted graph.

We show that $H_X-\{a,b\}$ is nonempty and connected unless $K[X]$ is a unit digon.
If $|X|\ge4$, then $C$ is simple and $C-\{a,b\}$ is connected, by the argument of Case~1 applied to $C$ and the edge $ab$.
Hence $H_X-\{a,b\}$ is nonempty and connected as well.
If $|X|=2$, then $K[X]$ is a digon.
If this digon is not a unit digon, then one of the two edges of $K[X]$ has mass $0$ and the other has mass $1$, so $H_X-\{a,b\}$ consists of a single subdivision vertex.

So suppose that $K[X]$ is not a unit digon.
By Lemma~\ref{lem:wyy-completion}, $H_X$ has an even subgraph $F_X$ that contains $ab$ and has excess at most $\beta(H_X)+1$.

Let $G$ be the expansion of $K$, and let $e_a$ and $e_b$ be the edges incident to $a$ and to $b$, respectively, on the paths of $G$ that replace the two edges of $\delta(X)$.
Since $G$ is connected and bridgeless, $G-\{e_a,e_b\}$ has exactly two components.
One of them is $H_X-ab$; let $Y$ be the other, and let $a'$ and $b'$ be the endpoints of $e_a$ and $e_b$ in $Y$.
We have $a'\ne b'$, since otherwise $a'$ would be a vertex of $K$ adjacent to both $a$ and $b$, and the third edge of $K$ at $a'$ would be a bridge of $K$.

Let $H_Y$ be the graph obtained from $Y$ by adding a new edge $a'b'$, and take $a'b'$ as the root of $H_Y$.
Since $G$ is simple and bridgeless, $H_Y-a'b'=Y$ is simple and $H_Y$ is connected, bridgeless, and subcubic.
So $(H_Y,a'b')$ is a rooted graph, and by Lemma~\ref{lem:wyy-completion}, $H_Y$ has an even subgraph $F_Y$ that contains $a'b'$ and has excess at most $\beta(H_Y)+\frac32$.

Let $F_G$ be the subgraph of $G$ obtained from the union of $F_X-ab$ and $F_Y-a'b'$ by adding the edges $e_a$ and $e_b$.
Then $F_G$ is an even subgraph of $G$ in which the cycle of $F_X$ containing $ab$ and the cycle of $F_Y$ containing $a'b'$ are replaced by a single cycle, and all other cycles and all isolated vertices are unchanged.
Hence $\exc(F_G)=\exc(F_X)+\exc(F_Y)-2$.
Every vertex of $G$ is a vertex of exactly one of $H_X$ and $H_Y$ and has the same degree there as in $G$, so $\beta(H_X)+\beta(H_Y)=\beta(G)=\beta_K$.
Therefore
\[
 \exc(F_G)\le\big(\beta(H_X)+1\big)+\big(\beta(H_Y)+\tfrac32\big)-2=\beta_K+\tfrac12 .
\]
Suppressing the subdivision vertices of $G$ gives an even subgraph of $K$ with the same excess, which proves the claim.

All $2$-edge cuts of $K$ and the sets $X_1,X_2$ can be found in polynomial time by deleting pairs of edges and inspecting the resulting components.
\end{proof}

\subsection{Lifting from a Pseudo-Kernel}\label{app:closing}

\begin{restated}{thm:S-overview}
Let $K$ be a kernel.
Let $\mathcal S$ be a nonempty set of vertex-disjoint unbalanced squares of $K$ whose heavy edges all have positive mass, and let $\mathcal T$ be a set of edges that guards $\mathcal S$.
Then there is an even subgraph $F$ of $K$ with
\[
 \exc(F)\le \tfrac14k+\tfrac12s+\tfrac14\big(1-|\mathcal S|+|\mathcal T|\big)+\tfrac12\Ndg(K) .
\]
Given $K$, $\mathcal S$, and $\mathcal T$, such an $F$ can be computed in polynomial time.
\end{restated}

Let $K$, $\mathcal S$ and $\mathcal T$ be as in the lemma; we call the edges of $\mathcal T$ \emph{guard edges}.
In $K$, a square of $\mathcal S$ has four ports, one at each vertex: an edge not in the square joining two of its vertices would form a digon or triangle meeting the square whose vertices all lie on it, and no guard edge could have an endpoint on it.
An \emph{$\mathcal S$-vertex} (resp. \emph{$\mathcal S$-edge}) is a vertex (resp. edge) of $K$ that lies on a square of $\mathcal S$.
An \emph{$\mathcal S$-port} is an edge of $K$ that is incident to an $\mathcal S$-vertex and is not an $\mathcal S$-edge.

\begin{proof}[Proof of Lemma~\ref{thm:S-overview}]
Let $R_1,\dots,R_{|\mathcal S|}$ be the squares of $\mathcal S$ in any order, and let $Q^{(0)}=K$ and $Q^{(j)}$ be the graph obtained from $Q^{(j-1)}$ by removing $R_j$, for $j=1,\dots,|\mathcal S|$; put $Q=Q^{(|\mathcal S|)}$.
For $j\le r$, an edge $e$ of $Q^{(r)}$ \emph{contains} an edge $h$ of $Q^{(j)}$ if $h$ lies on the path of $Q^{(j)}$ obtained by expanding $e$ (which is $e$ itself if $e$ is an edge of $Q^{(j)}$).
These paths are edge-disjoint in $Q^{(j)}$, so an edge of $Q^{(j)}$ that is not deleted by a later removal is contained in exactly one edge of $Q^{(r)}$.

By Lemma~\ref{lem:square-removal}, each $Q^{(j)}$ is a pseudo-kernel.
A square of $\mathcal S$ is unchanged until it is removed.
Indeed, the squares of $\mathcal S$ are vertex-disjoint, and an edge of a square $R'\in\mathcal S$ cannot be the edge $f$ of a cut $\{ad,bc,f\}$ used to remove another square $R$: the cycle $R'$ meets every cut in an even number of edges and contains neither $ad$ nor $bc$.

Removing a square of $\mathcal S$ deletes one opposite pair of its edges, so each $\mathcal S$-vertex keeps exactly one $\mathcal S$-edge and its $\mathcal S$-port, and every suppressed vertex is an $\mathcal S$-vertex.
So each edge of $Q$ is either an edge of $K$ or it expands to a path of $K$ whose edges alternate between $\mathcal S$-ports and $\mathcal S$-edges, beginning and ending with $\mathcal S$-ports; in the latter case it contains an $\mathcal S$-edge.
Thus every edge of $Q$ either contains an $\mathcal S$-edge or is an edge of $K$ containing none; we call the latter a \emph{$K$-edge}.
A $K$-edge is never deleted, and its mass changes only when \ref{op:R1} adds $\Lambda\ge2$ to it as the edge $f$.

Let $\rho_1,\rho_2$ be the numbers of squares removed by~\ref{op:R1} and~\ref{op:R2}, respectively, so that $\rho_1+\rho_2=|\mathcal S|$, and let $c$ be the number of components of $Q$.
Note that \ref{op:R1} does not increase the number of components and \ref{op:R2} can increase the number of components by at most one.
Since $K$ is connected,
\begin{equation}\label{eq:components}
 c\le1+\rho_2.
\end{equation}

The squares removed by~\ref{op:R1} leave the following parity relation.

\begin{claim}\label{cl:cut-parity}
Suppose that $R_j=abcd$, with heavy edges $ab,cd$, is removed by~\ref{op:R1} with the $3$-edge cut $\delta(Y)=\{ad,bc,f\}$.
For every $r\ge j$, let $h_1,h_2,h_3$ be the edges of $Q^{(r)}$ containing $ad$, $bc$ and $f$, respectively.
Then $h_1,h_2,h_3$ are three distinct edges of one cubic component of $Q^{(r)}$, $h_3$ has mass at least two, and every even subgraph of $Q^{(r)}$ uses an even number of them.
\end{claim}

\begin{proof}[Proof of Claim~\ref{cl:cut-parity}]
We first show the parity statement, counting $h_1,h_2,h_3$ with multiplicity if any coincide.
In the graph $Q''$ formed while removing $R_j$, the edges $ad,bc,f$ form the cut $\delta(Y)$.
An even subgraph of $Q^{(j)}$ expands to an even subgraph of $Q''$ that uses each of $ad$, $bc$, $f$ exactly when it uses the edge of $Q^{(j)}$ containing it, so the statement holds for $r=j$.

Now let $r>j$.
None of the edges of $Q^{(j)}$ containing $ad,bc,f$ belongs to a square $R_{j'}$ with $j'>j$.
The first two contain edges of $R_j$, and the third contains $f$, whose mass has changed, while every remaining square keeps its edges and masses from $K$, as shown above.
Filling a later square changes an even subgraph only on the edges of that square, so it does not change which of these three edges are used.
Lifting an even subgraph of $Q^{(r)}$ back to $Q^{(j)}$ therefore gives the same parity.

Every edge of a pseudo-kernel lies on a cycle, and a cycle is an even subgraph.
If two or all three of $h_1,h_2,h_3$ coincided, or if they did not lie in one component, then some cycle would use an odd number of them, counted with multiplicity.
So they are distinct edges of one component, which is not a cycle component, since its cycle would use all three.

Removing $R_j$ adds $\Lambda\ge2$ to the mass of $f$.
Later removals do not decrease the mass of the edge containing $f$, so $h_3$ has mass at least two.
\end{proof}

Let $Q_1,\dots,Q_c$ be the components of $Q$.
For each component $Q_i$, define $d_i$, $N_{\mathrm{dg},i}$, $t_i$, $z_i$ as follows:
\begin{itemize}
\item $d_i$ is the number of $\mathcal S$-edges contained in edges of $Q_i$,
\item $N_{\mathrm{dg},i}$ is the number of unit digons of $K$ whose two edges are $K$-edges of $Q_i$,
\item $t_i$ is the number of guard edges in $Q_i$,
\item $z_i$ is the number of massless digons in $Q_i$.
\end{itemize}
A guard edge is not incident to an $\mathcal S$-vertex, so it is never deleted or suppressed, and remains an edge of exactly one component $Q_i$, although its mass may have increased.

Consider a massless digon $e,e'$ in a cubic component of $Q$.
Two $K$-edges that are parallel in $Q$ are parallel in $K$, and a $K$-edge of mass $0$ has mass $0$ in $K$; since $K$ has no massless digon, one of the edges, say $e$, contains an $\mathcal S$-edge of a square $R$ of $\mathcal S$.
Since $e$ has mass $0$, that $\mathcal S$-edge is not a heavy edge of $R$, so $R=abcd$ was removed by~\ref{op:R1} with some cut $\{ad,bc,f\}$, and we may assume that $e$ contains $ad$.
By Claim~\ref{cl:cut-parity}, the edges of $Q$ containing $ad,bc,f$ are distinct, and the digon $e,e'$, being an even subgraph of $Q$, uses an even number of them.
It uses $e$, so it uses exactly one other, and this is not the edge containing $f$, which has mass at least two.
Hence $e'$ contains $bc$, the other light edge of $R$.

In particular, the other edge of a massless digon containing $e$ is determined by $e$, so an edge cannot belong to two massless digons.
Thus different massless digons come from different squares and contain distinct $\mathcal S$-edges.
Each square keeps two of its four $\mathcal S$-edges, and the unit digons and guard edges counted in the different components are disjoint; consequently
\begin{equation}\label{eq:piece-sums}
 \begin{gathered}
 \sum_i d_i=2|\mathcal S|,\qquad \sum_i z_i\le \rho_1,\qquad d_i\ge2z_i,\\
 \sum_iN_{\mathrm{dg},i}\le \Ndg(K),\qquad \sum_it_i=|\mathcal T| .
 \end{gathered}
\end{equation}
Moreover $d_i\ge1$ for every $i$.
For a cycle component this holds because its vertices are $\mathcal S$-vertices, each of which keeps an $\mathcal S$-edge.
If no edge of a cubic component contained an $\mathcal S$-edge, then all its edges would be $K$-edges and none of its vertices $\mathcal S$-vertices, so it would be a component of $K$; this is impossible, since $K$ is connected and at least one square has been removed.

Put $\beta_i=\beta_{Q_i}$.
We will construct an even subgraph $F_i$ of each $Q_i$ satisfying
\begin{equation}\label{eq:block-cases}
 \exc(F_i)\le
 \begin{cases}
  \beta_i+\dfrac{z_i+1}2, & \text{or}\\[1ex]
  \beta_i+1 & \text{with } d_i+t_i\ge3 \text{ or } N_{\mathrm{dg},i}\ge1 .
 \end{cases}
\end{equation}
Either alternative implies
\begin{equation}\label{eq:block-bound}
 \exc(F_i)\le \beta_i+\frac{d_i+1+z_i+t_i}4+\frac{N_{\mathrm{dg},i}}2 .
\end{equation}
For the first, $d_i\ge\max\{1,2z_i\}\ge z_i+1$ gives $\frac{z_i+1}2\le\frac{d_i+1+z_i}4$.
For the second, if $d_i+t_i\ge3$ then $\frac{d_i+1+t_i}4\ge1$, and if $N_{\mathrm{dg},i}\ge1$ then $\frac{d_i+1}4+\frac{N_{\mathrm{dg},i}}2\ge\frac12+\frac12$, since $d_i\ge1$.
We consider three cases.

\textbf{Case 1: $Q_i$ is a cycle component.}
We first show that $Q_i$ contains at least three $\mathcal S$-edges.
Let $C$ be the cycle of $K$ obtained by expanding the edges of $Q_i$.
Every vertex of $C$ is an $\mathcal S$-vertex: the vertices of $Q_i$ have degree two, and the others were suppressed.
So the edges of $C$ alternate between $\mathcal S$-edges and $\mathcal S$-ports.
If $C$ had at most two $\mathcal S$-edges, it would be a digon or a square meeting a square of $\mathcal S$; since $\mathcal T$ guards $\mathcal S$, $C$ would contain an endpoint of an edge of $\mathcal T$.
But all vertices of $C$ belong to squares of $\mathcal S$, while no edge of $\mathcal{T}$ has an endpoint on a square of $\mathcal S$, a contradiction.

None of these $\mathcal S$-edges is a light edge, since by Claim~\ref{cl:cut-parity} the edge of $Q$ containing a light edge lies in a cubic component, so they are heavy edges, which have positive mass by~\eqref{eq:R2-masses}.
Since a cycle component has no degree-three vertices, $\beta_i$ is half its total mass, so $\beta_i\ge\frac32$.
The even subgraph consisting of the cycle has excess $2\le \beta_i+\frac12\le \beta_i+\frac{z_i+1}2$, which is the first alternative of~\eqref{eq:block-cases}.

\textbf{Case 2: $Q_i$ is cubic and has an edge of mass at least two.}
Add one to the mass of one edge of each of the $z_i$ massless digons (if any).
These digons are edge-disjoint, so the result is a kernel with budget $\beta_i+\frac{z_i}2$ that still has an edge of mass at least two.
By Lemma~\ref{lem:closing} at that edge, it has an even subgraph of excess at most $\beta_i+\frac{z_i+1}2$, and the excess of this even subgraph with the original masses is no larger.
This is the first alternative of~\eqref{eq:block-cases}.

\textbf{Case 3: $Q_i$ is cubic and every edge has mass $0$ or $1$.}
Then no $\mathcal S$-edge contained in an edge of $Q_i$ is light.
Indeed, a light $\mathcal S$-edge comes from a square removed by~\ref{op:R1}, and by Claim~\ref{cl:cut-parity} the edge of $Q$ containing the edge $f$ of its cut has mass at least two and lies in the same component as the edge containing that $\mathcal S$-edge, namely $Q_i$.
In particular $z_i=0$, since each massless digon contains light $\mathcal S$-edges, so $Q_i$ is a kernel.
Every $\mathcal S$-edge in $Q_i$ is heavy and so has positive mass by~\eqref{eq:R2-masses}; hence an edge of $Q_i$, having mass at most one, contains at most one $\mathcal S$-edge.
Since $d_i\ge1$, we may apply Lemma~\ref{lem:closing} to an edge $e_i$ of $Q_i$ containing an $\mathcal S$-edge.
If this gives an even subgraph of excess at most $\beta_i+\frac12$, then the first alternative of~\eqref{eq:block-cases} holds.
Otherwise we obtain an even subgraph of excess at most $\beta_i+1$ and a unit digon $e,e'$ of $Q_i$ avoiding $e_i$, and we show that the second alternative holds.
\begin{itemize}
\item If neither $e$ nor $e'$ contains an $\mathcal S$-edge, both are $K$-edges. They are parallel in $K$, and they have mass one in $K$ too, since the mass of a $K$-edge changes only by an increase of at least two. So $e,e'$ is a unit digon of $K$ and $N_{\mathrm{dg},i}\ge1$.
\item If both contain $\mathcal S$-edges, then $e$, $e'$ and $e_i$ contain three distinct $\mathcal S$-edges, so $d_i\ge3$.
\item Suppose exactly one, say $e$, contains an $\mathcal S$-edge $uv$ of a square $R\in\mathcal S$.
Then $d_i\ge2$, using $e$ and $e_i$.
The edge $e$ expands to the path $u'uvv'$ of $K$, where $u'u,vv'$ are ports of $R$, and $e'=u'v'$ is an edge of $K$.
So the digon $e,e'$ expands to the square $u'uvv'$ of $K$, which meets $R$ but is not $R$, and hence is not in $\mathcal S$.
Since $\mathcal T$ guards $\mathcal S$ and no edge of $\mathcal T$ has an endpoint on $R$, one of $u',v'$ is an endpoint of an edge of $\mathcal T$.
That edge is a guard edge in $Q_i$, so $t_i\ge1$ and $d_i+t_i\ge3$.
\end{itemize}

\emph{Counting and lifting.} Let $\lambda_j$ be the total mass of the light edges of $R_j$, and put $\phi_j=0$ if $R_j$ is removed by~\ref{op:R1} and $\phi_j=\lambda_j$ if it is removed by~\ref{op:R2}.
By~\eqref{eq:budget-drop}, $\beta_{Q^{(j-1)}}-\beta_{Q^{(j)}}=1+\phi_j$ for each $j$, so
\begin{equation}\label{eq:q-sum}
 \sum_i\beta_i=\beta_Q=\beta_K-|\mathcal S|-\sum_{j=1}^{|\mathcal S|}\phi_j .
\end{equation}
The union $F^{(|\mathcal S|)}$ of the even subgraphs $F_i$ is an even subgraph of $Q$ with $\exc(F^{(|\mathcal S|)})=\sum_i\exc(F_i)$, since isolated vertices, cycles and unused mass are counted componentwise.
For $j=|\mathcal S|,\dots,1$, let $F^{(j-1)}$ be the even subgraph of $Q^{(j-1)}$ obtained by filling $R_j$ in $F^{(j)}$.
By Lemma~\ref{lem:square-lift}, applied to $Q^{(j-1)}$ and $R_j$, we have $\exc(F^{(j-1)})\le\exc(F^{(j)})+\phi_j$.
Hence $F=F^{(0)}$ is an even subgraph of $K$ with
\begin{align*}
 \exc(F)&\le\sum_i\exc(F_i)+\sum_{j=1}^{|\mathcal S|}\phi_j\\
 &\le \beta_K-|\mathcal S|+\sum_i\frac{d_i+1+z_i+t_i}4+\sum_i\frac{N_{\mathrm{dg},i}}2
 &&\text{by~\eqref{eq:block-bound} and~\eqref{eq:q-sum}}\\
 &\le \beta_K-|\mathcal S|+\frac{2|\mathcal S|+c+\rho_1+|\mathcal T|}4+\frac{\Ndg(K)}2
 &&\text{by~\eqref{eq:piece-sums}}\\
 &\le \beta_K-|\mathcal S|+\frac{2|\mathcal S|+1+\rho_2+\rho_1+|\mathcal T|}4+\frac{\Ndg(K)}2
 &&\text{by~\eqref{eq:components}}\\
 &=\beta_K+\frac{1-|\mathcal S|+|\mathcal T|}4+\frac{\Ndg(K)}2
 &&\text{since $\rho_1+\rho_2=|\mathcal S|$,}
\end{align*}
which is the bound of the lemma.

\emph{Running time.} There are $|\mathcal S|$ operations, and each operation and each lift takes polynomial time.
No operation increases the total mass, and Case~2 adds mass at most $\rho_1\le k$ in total; so the components have together at most $k$ vertices and mass $s+k$, and Lemma~\ref{lem:closing} runs in polynomial time, with a constant number of applications of Lemma~\ref{lem:wyy-completion} per component, each to a graph with at most $n+k$ vertices.
\end{proof}

\section{Omitted Proofs from Section~\ref{sec:linkingtwo}}
\label{appcopy:sec:proof}
First we recall our choice of allowances.
\begin{restated}[Definition]{def:allowances-overview}
Let $R$ be a region of a kernel $K$.
If $R$ has at most three ports or $R$ is separating, then put $\alpha_R=\frac25|V(R)|$.
If $R$ is a nonseparating free square, put $\alpha_R=\frac85$ if $R$ is balanced and $\alpha_R=\frac95$ if $R$ is unbalanced.
If $R=L_r$, $r\ge3$, is a nonseparating ladder region with minimum rung mass $m$, put
\[
 \alpha_R=\begin{cases}
  \max\bigl\{\frac{12}5,\ \min\{m+\frac{11}5,\frac{14}5\}\bigr\} & \text{if $r=3$},\\[3pt]
  \max\bigl\{\frac25|V(R)|,\ \min\{m+\frac{13}5,r+\frac35\}\bigr\} & \text{if $r\ge4$}.
 \end{cases}
\]
\end{restated}

\subsection{Proof of Lemma~\ref{lem:allowances-adequate-overview}}\label{appcopy:sec:allowances}

\begin{restated}{lem:allowances-adequate-overview}
The allowances in Definition~\ref{def:allowances-overview} are adequate.
\end{restated}
Let $\alpha_R$ be as in Definition~\ref{def:allowances-overview}.
For every region $R$ and every state $S$ of $R$, we have
\begin{equation}\label{appcopy:eq:pointwise}
 \exc^+(R,S)-\exc(R,S)=\ch_R(S)\le\tfrac25|R| .
\end{equation}

\begin{lemma}\label{appcopy:lem:cleansquare}
Let $R$ be a nonseparating free square, and let $\alpha_R$ be as in Definition~\ref{def:allowances-overview}.
Then $\alpha_R$ is an adequate allowance for $R$.
\end{lemma}

\begin{proof}
Label the vertices of $R$ as $1,2,3,4$ in cyclic order, let $\mu_i$ be the mass of the edge $e_i$ joining $i$ and $i+1$ (indices modulo $4$), and choose the labels so that the two opposite pair mass sums are $\lambda=\mu_1+\mu_3\le \Lambda=\mu_2+\mu_4$.
Recall that $R$ is balanced exactly when $\Lambda-\lambda\le1$.
For $i=1,\dots,4$, we label the port incident to vertex $i$ also as port $i$.

\emph{Condition~\ref{ad:pointwise-overview}.} Both values of $\alpha_R$, $\frac85$ and $\frac95$, are at least $\frac25|R|=\frac85$, so condition~\ref{ad:pointwise-overview} holds by~\eqref{appcopy:eq:pointwise}.

\emph{Condition~\ref{ad:pairsum-overview}.}
We first show that $\sigma_1(R)\ge\lambda$.
For a complementary pair $(S,\bar S)$ of states, let $J$ be a $T_S$-join and $J'$ a $T_{\bar S}$-join of $R$, with these respective port states.
Since $T_S\triangle T_{\bar S}=V(R)$, $J\triangle J'$ is a $V(R)$-join of $R$.
Since $R$ is a square, $J\triangle J'$ is in fact a perfect matching of $R$.
Each edge of $J\triangle J'$ is omitted by one of $J,J'$, so $\mu(R\setminus J)+\mu(R\setminus J')\ge\lambda$.
Hence $\sigma_1(R)\ge\lambda$.

For the complementary pair $(12,34)$, the joins of its two states, each consisting of a single three-edge path avoiding $e_1$ and $e_3$, respectively, omit masses $\mu_1$ and $\mu_3$, with $\mu_1+\mu_3=\lambda$, so the charged pair sum is at most $\lambda+\frac85$.
For the complementary pair $(\emp,1234)$, the joins of its two states, consisting of the $4$-cycle and the perfect matching $\{e_2,e_4\}$ used as two open paths, show that the charged pair sum is at most $2+\lambda+\frac85 = \lambda+\frac{18}5$.
Since this bound is the larger of the two, we have $\sigma^+_2(R)\le \lambda+\frac{18}5\le \sigma_1(R)+2\cdot\frac95$.
Hence, $\frac95$ is adequate.

If the square is balanced, the pair $(23,14)$, with the three-edge paths avoiding $e_2$ and $e_4$, gives charged pair sum at most $\Lambda+\frac85\le\lambda+1+\frac85$.
With the first pair $(12,34)$, this gives $\sigma^+_2(R)\le\lambda+\frac{13}5\le \sigma_1(R)+2\cdot\frac85$, so $\frac85$ is adequate.
\end{proof}

Given a ladder $L_r$, we define the following terms.
A \emph{cell} is the $4$-cycle $t_jt_{j+1}b_{j+1}b_j$ between consecutive columns $j$ and $j+1$, and the \emph{rail cut} at that place is the pair of rails $T_j,B_j$.
A state is \emph{mixed} at the left end when it uses exactly one of the two left ports and \emph{unmixed} otherwise.
Note that there are two complementary pairs of mixed states, namely $(13,24)$ and $(14,23)$.

The two \emph{zigzags} are the two spanning paths of $L_r$ that use all rungs and exactly one rail at each rail cut (Figure~\ref{appcopy:fig:zigzag}(a)).
These are joins for a complementary pair of mixed states, and every rail belongs to exactly one of them.
For a rung $t_jb_j$, the two \emph{zigzags toggled at $t_jb_j$} are the two paths of $L_r$ that use all rungs except $t_jb_j$ and exactly one rail at each rail cut (Figure~\ref{appcopy:fig:zigzag}(b)).
These are joins for the other complementary pair of mixed states, with exactly one of $t_j, b_j$ being an isolated vertex in each, and every rail belongs to exactly one of them.

The two \emph{cell joins} consist of alternate cells: one is the union of the cells between columns $i$ and $i+1$ with $i$ odd, the other those with $i$ even, and each also contains every end rung that lies in none of its cells, as an open path between the two ports at that end (Figure~\ref{appcopy:fig:zigzag}(c),(d)).
Every rail belongs to exactly one of them and every rung to both; they are joins for $(12,34)$ if $r$ is odd and for $(\emp,1234)$ if $r$ is even.
We write $\mu_{\rm rails}$ to denote the sum of the masses on all rails.

\begin{lemma}\label{appcopy:lem:ladder}
Let $R=L_r$, $r\ge3$, be a nonseparating ladder region with minimum rung mass $m$, and let $\alpha_R$ be as in Definition~\ref{def:allowances-overview}.
Then $\alpha_R$ is an adequate allowance for $R$.
\end{lemma}

\begin{figure}[t]
\centering
\begin{subfigure}{0.24\textwidth}
\centering
\begin{tikzpicture}[zz]
\LadBase{0}{2.6}{4}\LadPorts{0}{2.6}{4}{pon}{poff}{poff}{pon}
\LR{0}{2.6}{0}\LB{0}{2.6}{0}\LR{0}{2.6}{1}\LT{0}{2.6}{1}\LR{0}{2.6}{2}\LB{0}{2.6}{2}
\LR{0}{2.6}{3}\LT{0}{2.6}{3}\LR{0}{2.6}{4}
\LadDots{0}{2.6}{4}
\LadBase{0}{0}{4}\LadPorts{0}{0}{4}{poff}{pon}{pon}{poff}
\LR{0}{0}{0}\LT{0}{0}{0}\LR{0}{0}{1}\LB{0}{0}{1}\LR{0}{0}{2}\LT{0}{0}{2}
\LR{0}{0}{3}\LB{0}{0}{3}\LR{0}{0}{4}
\LadDots{0}{0}{4}
\end{tikzpicture}
\caption{$(14,23)$}
\end{subfigure}\hfill
\begin{subfigure}{0.24\textwidth}
\centering
\begin{tikzpicture}[zz]
\LadBase{0}{2.6}{4}\LadPorts{0}{2.6}{4}{pon}{poff}{pon}{poff}
\LR{0}{2.6}{0}\LB{0}{2.6}{0}\LR{0}{2.6}{1}\LT{0}{2.6}{1}\LT{0}{2.6}{2}
\LR{0}{2.6}{3}\LB{0}{2.6}{3}\LR{0}{2.6}{4}
\LadDots{0}{2.6}{4}
\node[iso] at (2,2.6) {};
\LadBase{0}{0}{4}\LadPorts{0}{0}{4}{poff}{pon}{poff}{pon}
\LR{0}{0}{0}\LT{0}{0}{0}\LR{0}{0}{1}\LB{0}{0}{1}\LB{0}{0}{2}
\LR{0}{0}{3}\LT{0}{0}{3}\LR{0}{0}{4}
\LadDots{0}{0}{4}
\node[iso] at (2,1) {};
\end{tikzpicture}
\caption{$(13,24)$}
\end{subfigure}\hfill
\begin{subfigure}{0.24\textwidth}
\centering
\begin{tikzpicture}[zz]
\LadBase{0}{2.6}{4}\LadPorts{0}{2.6}{4}{pon}{pon}{poff}{poff}
\LR{0}{2.6}{0}\LR{0}{2.6}{1}\LT{0}{2.6}{1}\LB{0}{2.6}{1}\LR{0}{2.6}{2}
\LR{0}{2.6}{3}\LT{0}{2.6}{3}\LB{0}{2.6}{3}\LR{0}{2.6}{4}
\LadDots{0}{2.6}{4}
\LadBase{0}{0}{4}\LadPorts{0}{0}{4}{poff}{poff}{pon}{pon}
\LR{0}{0}{0}\LT{0}{0}{0}\LB{0}{0}{0}\LR{0}{0}{1}
\LR{0}{0}{2}\LT{0}{0}{2}\LB{0}{0}{2}\LR{0}{0}{3}\LR{0}{0}{4}
\LadDots{0}{0}{4}
\end{tikzpicture}
\caption{$(12,34)$}
\end{subfigure}\hfill
\begin{subfigure}{0.24\textwidth}
\centering
\begin{tikzpicture}[zz]
\LadBase{0}{2.6}{5}\LadPorts{0}{2.6}{5}{poff}{poff}{poff}{poff}
\LR{0}{2.6}{0}\LT{0}{2.6}{0}\LB{0}{2.6}{0}\LR{0}{2.6}{1}
\LR{0}{2.6}{2}\LT{0}{2.6}{2}\LB{0}{2.6}{2}\LR{0}{2.6}{3}
\LR{0}{2.6}{4}\LT{0}{2.6}{4}\LB{0}{2.6}{4}\LR{0}{2.6}{5}
\LadDots{0}{2.6}{5}
\LadBase{0}{0}{5}\LadPorts{0}{0}{5}{pon}{pon}{pon}{pon}
\LR{0}{0}{0}\LR{0}{0}{1}\LT{0}{0}{1}\LB{0}{0}{1}\LR{0}{0}{2}
\LR{0}{0}{3}\LT{0}{0}{3}\LB{0}{0}{3}\LR{0}{0}{4}\LR{0}{0}{5}
\LadDots{0}{0}{5}
\end{tikzpicture}
\caption{$(\emp,1234)$}
\end{subfigure}
\caption{(a) The two zigzags of $L_5$.
(b) The zigzags of $L_5$ toggled at $t_3b_3$.
(c), (d) The cell joins of $L_5$ and of $L_6$.
Thick edges and port half-edges are used; circled vertices are isolated.}
\label{appcopy:fig:zigzag}
\end{figure}

\begin{proof}
By Definition~\ref{def:allowances-overview}, $\alpha_R\ge\frac25|R|$, so condition~\ref{ad:pointwise-overview} holds by~\eqref{appcopy:eq:pointwise}.
For condition~\ref{ad:pairsum-overview}, we compare two minimum-excess joins for a minimizing pair of states.
If they agree on a rail cut, exchanging their portions on one side gives a second pair of states; if they disagree at every rail cut, explicit zigzag and cell joins give the required bounds.
In either case we show
\begin{equation}\label{appcopy:eq:ladder-pairsum}
 \sigma^+_2(R)\le \sigma_1(R)+2\min\Big\{m+\frac{13}5,\ r+\frac35\Big\};
\end{equation}
if $r=3$, we also show
\begin{equation}\label{appcopy:eq:ladder-pairsum3}
 \sigma^+_2(R)\le \sigma_1(R)+2\min\Big\{m+\frac{11}5,\ \frac{14}5\Big\}.
\end{equation}

Recall that the charges of any complementary pair $(S,\bar S)$ of states sum to at most $\frac{16}5$ (Appendix~\ref{appcopy:sec:matching-profiles}).
For $r=3$ this improves to $\frac{12}5$ when $S,\bar S$ are unmixed: the states $12$ and $34$ have charge $\frac45$ each, and the states $\emp$ and $1234$ have charges $0$ and $\frac{12}5$.

Let $(A,\bar A)$ be a complementary pair with $\exc(R,A)+\exc(R,\bar A)=\sigma_1(R)$, and let $J,J'$ be a $T_A$-join and a $T_{\bar A}$-join minimizing local excess for their respective states $A$ and $\bar A$.
Then $T:=T_A\triangle T_{\bar A}$ is exactly the set of the four corners, and $J\triangle J'$ is a $T$-join of $R$.
Hence, every rail cut contains an even number ($0$ or $2$) of edges of $J\triangle J'$.
So at every rail cut the pair of rails used by $J$ equals or complements the pair used by $J'$.
Since $\sigma^+_2(R)$ is at most the larger charged pair sum of any two different complementary pairs, it suffices to exhibit two suitable pairs.
We consider two cases.

\textbf{Case 1: the joins $J$ and $J'$ agree on some rail cut.} Exchange the parts of $J,J'$ left of that rail cut, including the left ports.
Degrees are preserved, the two new states form a different complementary pair (both left ports are toggled), and omitted mass and isolated vertices are preserved in total.
We claim that the total number of cycles of the two joins grows by at most one.
Indeed, cycles avoiding the rail cut are merely exchanged.
A cycle crossing the rail cut uses both of its rails, so each of $J$, $J'$, and the two new joins has at most one such cycle.
If both new joins have one, then the parts of $J$ and of $J'$ on each side of the rail cut join the two rails, so $J$ and $J'$ had one each as well.
This proves the claim.
So the new pair has pair sum at most $\sigma_1(R)+2$ and charged pair sum at most $\sigma_1(R)+2+\frac{16}5=\sigma_1(R)+\frac{26}5$, while $(A,\bar A)$ has charged pair sum at most $\sigma_1(R)+\frac{16}5$.
Therefore $\sigma^+_2(R)\le \sigma_1(R)+2\cdot\frac{13}5$, which implies~\eqref{appcopy:eq:ladder-pairsum}.

For $r=3$, if $(A,\bar A)$ is unmixed, then so is the new pair, since both left ports are toggled.
By the improved bound $\frac{12}5$ on the charge sums of unmixed state pairs for $r=3$, both pairs have charged pair sum at most $\sigma_1(R)+2+\frac{12}5 = \sigma_1(R)+2\cdot \frac{11}5$, giving~\eqref{appcopy:eq:ladder-pairsum3}.
If $(A,\bar A)$ is mixed, the left part contains exactly one vertex of each of $T_A$ and $T_{\bar A}$, so each of $J,J'$ uses exactly one rail of the agreeing rail cut.
Then no cycle crosses that cut, the exchange keeps the number of cycles, and both pairs have charged pair sum at most $\sigma_1(R)+\frac{16}5\le\sigma_1(R)+2\cdot\frac{11}5$, also giving~\eqref{appcopy:eq:ladder-pairsum3}.

\textbf{Case 2: the joins $J$ and $J'$ are complementary on every rail cut.} Then every rail is omitted by exactly one of $J,J'$, so $\sigma_1(R)\ge \mu_{\rm rails}$.
Let $t_jb_j$ be a rung of minimum mass $m$, and recall that each rail is omitted by exactly one zigzag and by exactly one zigzag toggled at $t_jb_j$.
The two zigzags are joins (each with one open path) for a complementary pair of mixed states with charged pair sum at most $\mu_{\rm rails}+\frac{16}5$.
The two zigzags toggled at $t_jb_j$ are joins (each with omitted rung $t_jb_j$ of mass $m$, one isolated vertex, and one open path) for a different complementary pair of mixed states with charged pair sum at most $\mu_{\rm rails}+2m+2+\frac{16}5$.
Hence, $\sigma^+_2(R)\le \sigma_1(R)+2(m+\frac{13}5)$.
For $r=3$, the states for the toggled zigzags are $13$ and $24$, and the two ports in each state are at distance two in $L_3$.
Hence, each state has charge $\frac65$, and the charged pair sum is at most $\mu_{\rm rails}+2m+2+\frac{12}5$, giving $\sigma^+_2(R)\le \sigma_1(R)+2(m+\frac{11}5)$.

Finally, the two cell joins together have $r-1$ cycles, omit no rungs, and omit every rail once, so the pair sum of their states is at most $\mu_{\rm rails}+2(r-1)$, and the charges of their states sum to at most $\frac{16}5$.
These states are unmixed, so the pair differs from the zigzag pair, and $\sigma^+_2(R)\le \sigma_1(R)+2(r-1)+\frac{16}5=\sigma_1(R)+2(r+\frac35)$.
For $r=3$ the states are $12,34$, of total charge $\frac85$, so $\sigma^+_2(R)\le \sigma_1(R)+4+\frac85=\sigma_1(R)+2\cdot\frac{14}5$.
\end{proof}

\begin{proof}[Proof of Lemma~\ref{lem:allowances-adequate-overview}]
If $R$ has at most three ports or $R$ is separating, then $\alpha_R=\frac25|R|$.
For such regions, adequacy consists of condition~\ref{ad:pointwise-overview} alone, so $\alpha_R$ is adequate by~\eqref{appcopy:eq:pointwise}.
For the remaining regions $R$ (nonseparating free squares and ladders), $\alpha_R$ is adequate by Lemmas~\ref{appcopy:lem:cleansquare} and~\ref{appcopy:lem:ladder}.
\end{proof}

\subsection{Proof of Lemma~\ref{lem:resource-overview}}\label{appcopy:sec:main-proof}
\begin{restated}{lem:resource-overview}
Let $K$ be a kernel with $k$ vertices.
Let $\alpha_R$ be as in Definition~\ref{def:allowances-overview}, with $\alpha(K)=\sum_R\alpha_R$, and let $W$ be as in Proposition~\ref{prop:compressed-overview}.
Then $\alpha(K)\le \frac25k+\frac85W$.
\end{restated}

\begin{proof}
We show $5\alpha(K)\le2k+8W$.
Recall that $W=\frac18(\Nsq(K)-|\cC|)+\sum_{R\in\cC}g_R$, so
\[
 2k+8W=2k+\Nsq(K)+\sum_{R\in\cC}(8g_R-1).
\]
We have $5\alpha(K)=\sum_R5\alpha_R$  and $\sum_R2|R|=2k$, since the regions partition $V(K)$.
So it suffices to show that every region $R$ satisfies
\[
 5\alpha_R\le\begin{cases}
  2|R|+8g_R-1 & \text{if $R$ is compressible},\\[2pt]
  2|R|+1 & \text{if $R$ is counted in $\Nsq(K)$},\\[2pt]
  2|R| & \text{otherwise}.
 \end{cases}
\]

If $R$ has at most three ports, is separating, or is a balanced free square, then $R$ is not compressible and $\alpha_R=\frac25|R|$ by definition, so $5\alpha_R=2|R|$ and $R$ satisfies the bound regardless of whether it is counted in $\Nsq(K)$.

If $R$ is a nonseparating unbalanced free square, then $|R|=4$ and $\alpha_R=\frac95$.
If one of its heavy edges has mass $0$, then $R$ is compressible and $g_R=\frac12$, which gives $5\alpha_R=9<11=2|R|+8g_R-1$.
Otherwise $R$ is not compressible and is counted in $\Nsq(K)$, and $5\alpha_R=9=2|R|+1$.

If $R=L_r$, $r\ge3$, is a nonseparating ladder with minimum rung mass $m=0$, then $R$ is not compressible, so it suffices to show $\alpha_R=\frac25|R|$.
Note $|R|=2r$.
If $r=3$, then $\alpha_R=\max\{\frac{12}5,\min\{\frac{11}5,\frac{14}5\}\}=\frac{12}5=\frac25|R|$.
If $r\ge4$, then $\alpha_R=\max\{\frac25|R|,\min\{\frac{13}5,\ r+\frac35\}\}=\max\{\frac25|R|,\frac{13}5\}=\frac25|R|$, since $|R|\ge8$.

If $R=L_r$, $r\ge3$, is a nonseparating ladder with minimum rung mass $m\ge1$, then $R$ is compressible, $|R|=2r$, and $g_R=\frac{m}2$.
If $r=3$, then $\alpha_R=\max\{\frac{12}5,\ \min\{m+\frac{11}5,\ \frac{14}5\}\}=\frac{14}5$, so $5\alpha_R=14<15\le11+4m=2|R|+8g_R-1$.
Suppose $r\ge4$.
Note that $2|R|+8g_R-1=4r+4m-1$, so it suffices to show that $5\alpha_R\le4r+4m-1$.
By definition, we have $5\alpha_R=\max\{4r,\ 5\min\{m+\frac{13}5,\ r+\frac35\}\}$.
The first term is $4r\le4r+4m-1$ since $m\geq 1$.
The second term satisfies
\[
 5\min\Big\{m+\frac{13}5,\ r+\frac35\Big\}
 \le4\Big(m+\frac{13}5\Big)+\Big(r+\frac35\Big)
 =4m+r+11\le4r+4m-1,
\]
since $12\le3r$.
Hence $5\alpha_R\le2|R|+8g_R-1$.
\end{proof}

\subsection{Proof of Lemma~\ref{lem:digonlb-overview}}\label{appcopy:sec:proof-digonlb}
\begin{restated}{lem:digonlb-overview}
Let $G$ be a simple $2$-connected subcubic graph on $n$ vertices and let $K$ be its kernel. If $K$ has at least two regions, then $n+\Ndg(K)\le\OPT(G)$.
\end{restated}

\begin{proof}
The traversals of a closed spanning walk of length $\ell$ form a connected multi-graph $\Gamma$ on $V(G)$ with $\ell$ edges, each a copy of an edge of $G$, in which every vertex has even degree, at least two.
So $\ell=\frac12\sum_x\deg_\Gamma(x)$.
In $G$, a unit digon of $K$ is a $4$-cycle $uavbu$ in which $a$ and $b$ have degree two; let $X=\{u,a,v,b\}$.
Then $\Gamma$ has at least four edges inside $X$, two at $a$ and two at $b$, and at least two edges leaving $X$, since $\Gamma$ is connected and even.
So the degrees in $\Gamma$ of the vertices of $X$ sum to at least $10$.
Digons of $K$ are vertex-disjoint: two digons sharing a vertex would share an edge, since $K$ is cubic, and then three parallel edges would form all of $K$, a single region.
So the unit digons give $\Ndg$ disjoint sets of four vertices of $G$, and $\ell\ge\frac12\bigl(2n+2\Ndg(K)\bigr)=n+\Ndg(K)$.
\end{proof}

\end{document}